\documentclass[preprint, nofootinbib, amsmath, amssymb, aps, superscriptaddress, prd, floatfix
]{revtex4-2}
\usepackage{placeins}
\usepackage{bm}
\usepackage{physics, amsmath, amsfonts, tensor, mathrsfs, mathtools, paralist, comment, setspace, enumerate, enumitem}
\usepackage{ascmac}
\usepackage{here}
\usepackage[font=small,labelfont=bf,justification=centering, singlelinecheck = false]{subcaption}
\usepackage[font=small,labelfont=bf,justification=Justified, singlelinecheck = false, format=plain]{caption}
\usepackage{graphicx, color}
\usepackage{hyperref}
\usepackage[mathlines]{lineno}
\hypersetup{%
bookmarksnumbered=true,%
bookmarksopen=true,%
colorlinks=true,%
linkcolor=blue,
citecolor=red,
}

\allowdisplaybreaks[4]

\newcommand{\nn}{\nonumber \\}
\newcommand{\e}{\mathrm{e}}

\newcommand{\figref}[1]{FIG.~\ref{#1}}

\newcommand{\secref}[1]{Sec.~\ref{#1}}
\newcommand{\appref}[1]{Appendix.~\ref{#1}}

\begin{document}
\count\footins = 1000
\preprint{YITP-26-189, ICTS/PCFT-26-104, RESCEU-39/26, IPMU26-0044}

\title{
General cubic curvature corrections to compact stars in gravitational EFTs
}

\author{Kota Numajiri}%
\email{kota.numajiri@yukawa.kyoto-u.ac.jp}
\affiliation{
Center for Gravitational Physics and Quantum Information,
Yukawa Institute for Theoretical Physics, Kyoto University, 606-8502, Kyoto, Japan
}

\author{Pengju Hu}
\email{pengjuhu@tju.edu.cn}
\affiliation{Center for Joint Quantum Studies and Department of Physics,
School of Science, Tianjin University, 135 Yaguan Road, Tianjin 300350, China}

\author{Yi Pang}
\email{pangyi1@tju.edu.cn}
\affiliation{Center for Joint Quantum Studies and Department of Physics,
School of Science, Tianjin University, 135 Yaguan Road, Tianjin 300350, China}
\affiliation{Peng Huanwu Center for Fundamental Theory, Hefei, Anhui 230026, China}

\author{Shinji Mukohyama}%
\email{shinji.mukohyama@yukawa.kyoto-u.ac.jp}
\affiliation{
Research Center for the Early Universe (RESCEU), Graduate School of Science, The
University of Tokyo, Hongo 7-3-1, Bunkyo-ku, Tokyo 113-0033, Japan
}
\affiliation{
Center for Gravitational Physics and Quantum Information,
Yukawa Institute for Theoretical Physics, Kyoto University, 606-8502, Kyoto, Japan
}
\affiliation{Kavli Institute for the Physics and Mathematics of the Universe (WPI),
The University of Tokyo Institutes for Advanced Study,
The University of Tokyo, Kashiwa, Chiba 277-8583, Japan}

\begin{abstract}
We investigate general cubic curvature corrections to compact stars within the effective field theory of gravity. Treating the eight independent six-derivative operators perturbatively, we construct static, spherically symmetric stellar solutions and compute corrections to their gravitational masses. To ensure regularity, we introduce a prescription for regularizing and smoothing the stellar equation of state. We find that different curvature operators induce distinct mass corrections, depending on the central pressure and equation of state. By examining perturbative consistency, we obtain indicative constraints on the EFT parameters that can be tighter than existing black-hole-based bounds. Our results demonstrate that neutron stars provide a complementary and potentially more sensitive probe of gravitational effective field theories, particularly of curvature operators inaccessible to vacuum black-hole observations.
\end{abstract}

\maketitle

\makeatletter
\let\l@subsubsection\@gobbletwo
\makeatother
\tableofcontents

\section{Introduction}

Since general relativity (GR) is perturbatively non-renormalizable, it is often regarded as the leading order of the effective field theory (EFT) of gravity. In the spirit of the UV-agnostic EFT formalism, general covariance requires higher-order curvature scalars as sub-leading corrections in the gravitational Lagrangian \cite{Metsaev:1986yb}. By summing up all possible operators, we can obtain the most general theory that obeys four-dimensional general covariance. The cutoff scale and the Wilson coefficient of each operator encapsulate information about the mass scale and the coupling of integrated-out UV particles. Hence, we can in principle obtain information about possible UV completions by constraining these constants. An important note is that this cutoff scale is not necessarily the Planck scale \cite{Endlich:2017tqa}. Even if the cutoff scale is $\Lambda\sim \mathrm{km}^{-1}$, which is relevant to astrophysical phenomena, ground-based experiments may not show significant deviations from Newton or Einstein theory. If the unknown UV completion is such that it reduces to GR in a small-curvature region, it is possible that the deviation does not appear in laboratory scales, but does in astrophysics scale. Not only the cutoff scale but the combination with the magnitude of the curvature can determine whether additional EFT operators come into play or not. In such a situation, testing the EFT of gravity with astrophysical phenomena has significance to explore the possible UV completion.

The observation \cite{LIGOScientific:2016lio, LIGOScientific:2018cki, LIGOScientific:2018dkp, LIGOScientific:2026qni, LIGOScientific:2026fcf, LIGOScientific:2026wpt, LIGOScientific:2026oim} of gravitational waves (GWs) from compact object binaries provides a hopeful window to test this EFT. The EFT corrections to black holes (BHs) and their coalescing dynamics have been extensively investigated so far, as such vacuum spacetimes can purely reflect the underlying theory of gravity. Based on the perturbatively modified solutions of the Schwarzschild \cite{Endlich:2017tqa} and the Kerr spacetimes \cite{Cano:2019ore, Cano:2022wwo, Reall:2019sah, Adair:2020vso, Ma:2024ulp, Fernandes:2025vxg}, previous papers have analyzed tidal response \cite{Katagiri:2024fpn, Barbosa:2025uau, Cano:2025zyk, Wilson-Gerow:2025xhr, Kobayashi:2025swn, Bhattacharyya:2025slf, Wang:2026qst, Chakraborty:2026dox, Silva:2026wui} and quasi-normal oscillations \cite{Cardoso:2018ptl, deRham:2020ejn, Cano:2021myl, Silva:2022srr, Hatsuda:2023geo, Silva:2024ffz, Cano:2024ezp, Boyce:2025fpr, Boyce:2026rnn, vanderSteen:2026qva, Boyce:2026pss}, which are dominant factors in inspiral and ringdown phases of coalescences, respectively. In particular, the latter direction includes developing the modified Teukolsky formalism \cite{Li:2022pcy, Cano:2023tmv, Cano:2023jbk, Yang:2026erj}, isospectrality breaking \cite{Li:2023ulk, Cano:2024wzo, Silva:2026jih, Chung:2026nwo}, and possible constraints from the conjectured causality condition \cite{deRham:2021bll, Melville:2024zjq, Juliano:2026usx}. Building on these advances, the time-domain waveform analysis has been performed in \cite{Sennett:2019bpc, Cayuso:2020lca, Payne:2024yhk, Maenaut:2024oci, Liu:2024atc, Cao:2025qws, Nakashi:2025fbr, Silva:2026jih, Cano:2026hlv, Zhu:2026dyu, Chung:2026nwo} to compare with the real observational data.
Beyond these directions, EFT-corrected quasi-periodic oscillations \cite{Allahyari:2025bvf, Lu:2025xlp} and the BH shadow \cite{Allahyari:2026kfx, Song:2026vck, Song:2026vck} have been studied to explore other types of observational constraints.

While such BH physics provides a clean test of gravity, they are actually insensitive to most of the possible EFT operators: these operators turn on only in non-vacuum spacetimes, as we will see later. It is therefore important to check the modifications to the gravitational field in the presence of matter components, as a complementary test to gravity in vacuum.

Among non-vacuum objects, one promising probe is neutron stars (NSs). Due to their high compactness and extremely dense interior, they serve as an ideal laboratory for testing the theory of strong gravity with matter, which is observationally accessible via GW detection and electromagnetic observations, including X-ray measurements via NICER \cite{Riley:2019yda, Miller:2019cac}. For each modified gravity theory, such relativistic stellar solutions and their accompanying phenomena have been investigated in the literature. In the case of scalar-tensor theories, for instance, static and rotating solutions have been discussed, highlighting suppression (screening) or enhancement (scalarization) of the additional scalar, and observational implications through the stellar mass-radius relation \cite{Damour:1993hw, Salgado:1998sg, Babichev:2009fi, Pani:2011xm, Kase:2013uja, Astashenok:2014nua, Maselli:2016gxk, Babichev:2016jom, Langlois:2017dyl, Brax:2017wcj, Crisostomi:2017lbg, Silva:2017uqg, Doneva:2017duq, Kobayashi:2018xvr, Numajiri:2021nsc, Numajiri:2023uif, Kuan:2023trn, Kuan:2023hrh, Mukohyama:2026jfb}. Further analyses on tidal deformations and the tidal response \cite{Yazadjiev:2018xxk, Saffer:2021gak, Creci:2023cfx, Kobayashi:2025bdh, Diedrichs:2025vhv}, quasi-normal oscillations \cite{Sotani:2004rq, Sotani:2005qx, Mendes:2018qwo, Blazquez-Salcedo:2018pxo, Blazquez-Salcedo:2020ibb, Dima:2021pwx}, their universal relations \cite{Doneva:2015hsa, Doneva:2016xmf, Blazquez-Salcedo:2022pwc, Lam:2024azd}, and NS cooling \cite{Dohi:2020bfs} aim at testing gravitational theories by utilizing rich observables of NSs.

We expect that NSs thus provide a complementary test of gravitational EFTs. Indeed, we can access the operators that are absent in vacuum. Combining this EFT approach to gravity with the physics of BHs and NSs, we can comprehensively explore the most general theory with massless spin-2 degrees of freedom and general covariance at the astrophysical scale, although we have to distinguish it from another uncertainty from the internal equations of state (EOSs). 

In this paper, we construct spherical hydrostatic solutions within the EFT of gravity, as the first step towards this goal. Here we focus on the parity-even dimension-six operators (those with six derivatives of the metric), since the dimension-four operators are severely constrained by short-distance experiments, and their (non-perturbative) influences on NS physics have been well investigated \cite{Numajiri:2023uif, Yazadjiev:2018xxk}. We treat the EFT corrections as linear perturbations around GR solutions, and numerically compute modified solutions for each operator comprehensively. Then we evaluate how such EFT extensions affect the stellar mass, and explain it in terms of the effective energy density that the EFT corrections introduce. 

Furthermore, we discuss a prescription for the equation of state (EOS) consistent with the gravitational EFT. In our perturbative construction, each EFT operator is written as a higher-order derivative of the background solutions. Using the background field equations (i.e., Tolman-Oppenheimer-Volkoff (TOV) equations), this indicates that the corresponding EOS must be smooth enough to avoid any divergence in the geometry. The polytropic EOSs and their piecewise families \cite{Read2008iy}, which are usually implemented for computations of NS solutions, can be unsuitable for this reason, particularly for the low-density regime or transition points. Therefore, we apply regularization to these low-density and transitional regions, ensuring that the solutions converge. We emphasize that this is a new recipe for an approximation ansatz of real EOSs, rather than a new theory of hadron physics.

This paper is organized as follows. We begin with the general discussion of the EFT of gravity and the dimension-six operators we consider in \secref{sec:general-th}. Then, \secref{sec:modified-TOV} introduces the background GR part and EFT perturbations of the field equations for a spherical hydrostatic system with appropriate boundary conditions. \secref{sec:EOS} suggests the regularized EOS prescription consistent with the higher-derivative nature of the gravitational EFT. In \secref{sec:results}, we briefly summarize the system we use and exhibit numerical results of the background solutions and EFT corrections on them. We show the profiles of background GR solutions and assess the influence of the regularizations. We then comprehensively analyze the EFT corrections on the stellar mass and their relation to the internal effective energy density profiles.
\secref{sec:conclusion} is dedicated to discussion and summary, including comments on expected observational constraints for EFT parameters and future research extensions. Appendices~\ref{sec:appEFT} and \ref{sec:appGAUGE} show the concrete expressions of the effective energy-momentum tensors from the EFT interactions, and the gauge choice in this paper, respectively.

We use the $c=G=1$ units and the curvature conventions based on \cite{Carroll:2004st} unless explicitly mentioned. We normalize various dimensionful quantities by the following values for a unit solar-mass object:
\begin{align}
    r_g = \frac{GM_\odot}{c^2}, \quad
    \epsilon_g = p_g = \frac{M_\odot c^2}{r_g^3}. \label{eq:def-epsilong-pg}
\end{align}

\section{The Effective Field Theory of Gravity in General Spacetime}
\label{sec:general-th}

Let us begin by introducing the effective field theory (EFT) of gravity for general four-dimensional spacetime \cite{Endlich:2017tqa, Cano:2019ore, deRham:2020ejn}.  The EFT corrections to the Einstein-Hilbert action are abstractly represented as
\begin{align}
    \mathcal{L}_{\rm eff}
    =\frac{M_{\mathrm{pl}}^2}{2}
    \sqrt{-g} 
    \qty(
    R
    +\frac{1}{\Lambda^2}\mathcal{L}_{\rm D4}
    +\frac{1}{\Lambda^4} \mathcal{L}_{\rm D6}
    +\frac{1}{\Lambda^6}\mathcal{L}_{\rm D8}
    + \cdots
    ).
\end{align}
The term $\mathcal{L}_{\rm D4}$ denotes the dimension-4 operators
\begin{align}
    \mathcal{L}_{\rm D4} 
    = \alpha_1 R_{\rm GB} 
    + \alpha_2 R_{\mu\nu\rho\sigma} \tilde{R}^{\mu\nu\rho\sigma}
    + \alpha_3 R_{\mu\nu} R^{\mu\nu}
    + \alpha_4 R^2,
\end{align}
with the Gauss-Bonnet term $R_{\rm GB} = R_{\mu\nu\rho\sigma}R^{\mu\nu\rho\sigma}-4R_{\mu\nu} R^{\mu\nu}+R^2$. The first and second (the Pontryagin topological invariant) terms are topological in the four-dimensional spacetime, so they do not contribute to any dynamics. The other two terms constitute a two-parameter space in the 4-derivative corrections to the non-vacuum spacetime. Terrestrial experiments probing departures from the Newtonian potential, including the E\"{o}t-Wash experiment, place sufficiently stringent non-perturbative bounds on the coefficients of the quadratic curvature terms \cite{Kapner:2006si, Cembranos:2008gj, Lee:2020zjt, Murata:2026llo}, so that we omit their contributions. At the next order, we find eight independent parity-even six-derivative terms \cite{Cano:2019ore, Allahyari:2025bvf}, using the Bianchi identity and integration by parts
\begin{align}
    \mathcal{L}_{\rm D6}
    = &
    \sum^{8}_{i=1} \beta_i \mathcal{L}^{(i)}_{\rm D6} \nn
    =&
    \beta_1 R\indices{_\mu_\nu^\rho^\sigma}
    R\indices{_\rho_\sigma^\delta^\gamma}
    R\indices{_\delta_\gamma^\mu^\nu}
    +\beta_2 R_{\mu \nu \rho \sigma} R^{\mu \nu \rho \sigma} R
    +\beta_3 R_{\mu \nu \rho \sigma} R^{\mu \rho} R^{\nu \sigma}
    \nn
    &
    +\beta_4 R\indices{_\mu^\nu} R\indices{_\nu^\rho} 
    R \indices{_\rho^\mu}
    +\beta_5 R_{\mu \nu} R^{\mu \nu} R
    +\beta_6 R^3
    +\beta_7 \nabla_\sigma R_{\mu \nu} \nabla^\sigma R^{\mu \nu}
    +\beta_{8} \nabla_\mu R \nabla^\mu R.
    \label{eq:dim6terms}
\end{align}
In vacuum spacetime, for instance, black hole solutions with a vanishing energy-momentum tensor, only the first two terms proportional to $\beta_1,\,\beta_2$ contribute, since the other terms bring $R, R_{\mu\nu}$ into the field equations, which vanish on the leading-order solution. In this case, one can constrain $\beta_1,\,\beta_2$ using the causality and quasi-periodic orbits \cite{deRham:2021bll, Allahyari:2025bvf}.
The more interesting case is when the leading-order solution represents a star with a nonvanishing energy-momentum tensor and all six-derivative terms contribute to the corrections. It is conceivable that only certain combinations of them are highly constrained by current experiments, leaving a large, less constrained parameter space. This motivates us to focus on six-derivative corrections to compact stars in this work.
\footnote{We assume that both the background curvature radius and the characteristic length scales of curvature variation are sufficiently larger than $\Lambda^{-1}$.
Under this assumption, the dimension-eight
and higher operators are expected to give subleading
contributions in the derivative expansion
\cite{deRham:2020ejn, Melville:2024zjq}.}

We note that, although some operators involving the Ricci tensor or Ricci scalar can be eliminated from the pure gravitational action through perturbative field redefinitions \cite{Endlich:2017tqa, Cano:2019ore}, such transformations generally induce non-minimal couplings in the matter sector. Unlike the vacuum black hole case, this complicates assumptions on the matter sector in the compact star system we will consider. Throughout this work, we therefore do not perform this redefinition, and adopt a frame in which matter is minimally coupled to the metric. 

It should also be noted that the parity-odd six-derivative terms do not contribute to the spherically symmetric case we study. In four-dimensional pure gravity, integration by parts and curvature identities reduce the six-derivative parity-odd sector to three independent cubic curvature terms before metric field redefinitions \cite{Martin-Garcia:2007bqa}. The corresponding Lagrangian is
\begin{equation}
\mathcal{L}_{\mathrm{odd}}^{(6)}
=\delta_1 R_{\mu\nu}{}^{\rho\sigma}R_{\rho\sigma}{}^{\alpha\beta}
\widetilde R_{\alpha\beta}{}^{\mu\nu}
+\delta_2 R\,R_{\mu\nu\rho\sigma}\widetilde R^{\mu\nu\rho\sigma}
+\delta_3\widetilde R_{\mu\nu\rho\sigma}R^{\mu\rho}R^{\nu\sigma}, 
\end{equation}
where $\widetilde R_{\mu\nu}{}^{\rho\sigma}
=\tfrac12\epsilon_{\mu\nu}{}^{\alpha\beta}R_{\alpha\beta}{}^{\rho\sigma}$, and the $\delta_i$ are constant couplings. 
If perturbative metric field redefinitions are allowed, only one independent parity-odd term remains in six-derivative gravity theory \cite{Cano:2019ore}.   On a spherically symmetric background, rotational symmetry allows only the $tt,tr,rr,\theta\theta,\phi\phi$ components of the equations of motion. These components are unchanged under the reflection $\phi\mapsto-\phi$. The same reflection reverses the volume tensor $\epsilon_{\mu\nu\rho\sigma}$, so the contribution from each parity-odd term changes sign. Each of the three contributions to the metric field equations therefore vanishes identically on a spherically symmetric background.

The general field equation with the dimension-six operators is
\begin{align}
    \kappa^2 T^{\rm mat}_{\mu\nu}
    = G_{\mu\nu} + \frac{1}{\Lambda^4} H^{\rm D6}_{\mu\nu}
    = G_{\mu\nu} + \frac{1}{\Lambda^4} \sum^{8}_{i=1} \beta_i
    H^{(i)}_{\mu\nu}
\end{align}
with the energy-momentum tensor for matter and the EFT interactions, respectively
\begin{align*}
    T^{\rm mat}_{\mu\nu} \equiv \frac{-2}{\sqrt{-g}} \frac{\delta S_{\rm mat}}{\delta g^{\mu\nu}},
    \quad
    H^{(i)}_{\mu\nu} \equiv
    \frac{1}{\sqrt{-g}} \frac{\delta \qty( \sqrt{-g}\mathcal{L}^{(i)}_{\rm D6})}{\delta g^{\mu\nu}}.
\end{align*}
where $\kappa^2=M_{\rm pl}^{-2}=8\pi G$. The concrete expression for each $H^{(i)}_{\mu\nu}$ is exhibited in \appref{sec:appEFT}.

\clearpage
\section{Spherically Symmetric Spacetime and EFT Correction}
\label{sec:modified-TOV}

The metric of the spherically symmetric star solution is
\footnote{Here we assume that the spherical symmetry is protected even if the perturbation is included.}
\begin{align}
    \dd{s}^2
    &=-f(r) \dd{t}^2
    + g(r)\dd{r}^2
    +r^2(\dd{\theta}^2
    +\sin^2 \theta \dd{\phi}^2).
\end{align}
We assume the matter sector consists of a perfect fluid with energy-momentum tensor 
\begin{align}
    T^{\rm mat}_{\mu\nu} = (\epsilon+p)u_\mu u_\nu +p g_{\mu\nu},
\end{align}
where $\epsilon$ and $p$ are total energy density and pressure, and $u_\mu = \qty{-\sqrt{f(r)}, 0, 0, 0}$ is the four-velocity of the fluid. We further assume that the equation of state does not depend on the EFT corrections (at least up to $\mathcal{O}(\zeta)$) after taking into account graviton loops, etc., and that it is of barotropic form, $\epsilon = \epsilon(p)$.

We shall compute the EFT corrections perturbatively by keeping terms up to first order in the six-derivative couplings. We expand the metric and the fluid variables around the background solution of the Einstein equation:
\begin{align}
    &f(r) = f_0(r) + \sum_{i}\zeta_i \delta f_i(r) + \order{\zeta^2}, \nn
    &g(r) = g_0(r) + \sum_{i} \zeta_i \delta g_i(r) + \order{\zeta^2}, \nn
    &\epsilon(r) = \epsilon_0(r) + \sum_{i} \zeta_i \delta \epsilon_i(r) + \order{\zeta^2}, \nn
    &p(r) = p_0(r) + \sum_{i} \zeta_i \delta p_i(r) + \order{\zeta^2}, 
\end{align}
with the EFT parameters $\zeta_i = \beta_i /(r_N^4 \Lambda^4)$ under some normalization length $r_N$. 
In addition, it is convenient to introduce the background mass function and its perturbation
\begin{align}
    &m_0 (r) \coloneqq \frac{r}{2} \qty(1-\frac{1}{g_0(r)}),
    \quad
    \delta m_i (r) \coloneqq \frac{r}{2} \frac{\delta g_i(r)}{\qty[g_0(r)]^2}.
    \label{eq:deltaM}
\end{align}
The current gauge condition is summarized in Appendix.~\ref{sec:appGAUGE}.
The background solutions with subscript 0 satisfy the usual Tolman-Oppenheimer-Volkoff (TOV) equation
\begin{align}
    \kappa^2 T^{(0)}_{\mu\nu} [f_0, g_0; \epsilon_0, p_0]
    = G^{(0)}_{\mu\nu}[f_0, g_0],
\end{align}
whose concrete system is as follows:
\begin{align}
    &\dv{m_0}{r} = \frac{1}{2} \kappa^2 r^2 \epsilon_0 ,\quad
    \dv{f_0}{r} = \frac{f_0\qty(2 m_0 + \kappa^2 r^3 p_0)}{r(r-2m_0)}, \quad
    \dv{p_0}{r} = -\frac{\epsilon_0 + p_0}{2f_0} \dv{f_0}{r}.
    \label{eq:TOV-eqs}
\end{align}
Under the assumption of the equation of state (EOS) $\epsilon=\epsilon(p)$, these equations are solved as a two-boundary-value problem, where the boundary conditions are specified at the center ($r=0$) and the surface ($r=r_s$) as 
\begin{align}
    m_0(0)=0, \quad
    p_0(r_s)=0, \quad
    f_0(r_s) = g_0(r_s)^{-1} = 1-\frac{2M}{r_s}.
    \label{eq:BGbc}
\end{align}
with the Schwarzschild mass $M$ of the star. The metric reduces to that of the Schwarzschild solution outside the star ($r>r_s$)
\begin{align}
    m_0(r)=M, \quad f_0(r) = g_0(r)^{-1} = 1-\frac{2M}{r}.
\end{align}

To solve these equations numerically, it is convenient to replace the integration variable $r$ with the pseudo-enthalpy \cite{Lindblom1992}
\begin{align}
    h (p) \coloneqq \int^p_0 \frac{\dd{p'} }{\epsilon(p')+p'}.
    \label{eq:ps-enth}
\end{align}
This quantity vanishes as $p\rightarrow 0$, and thus this replacement makes the integration domain fixed as $0 \leq h \leq h_c = h(r=0)$. The TOV equations \eqref{eq:TOV-eqs} after the replacement become
\begin{align}
    &\dv{m_0}{h} = \frac{1}{2} \kappa^2 r^2 \epsilon_0 \dv{r}{h},\\
    &\dv{r}{h} = - \frac{2r(r-2m_0)}{\qty(2 m_0 + \kappa^2 r^3 p_0)},
\end{align}
and
\begin{align}
    f_0(r) = C_0 \e^{-2h},
\end{align}
with a constant $C_0$ fixed by the boundary conditions \eqref{eq:BGbc}. We employ this version of the TOV equations to compute the numerical background solutions, ensuring sufficient accuracy in the vicinity of the surface.

As we will see later, for the perturbative EFT corrections to be well-behaved, the leading-order solutions need to be sufficiently smooth. This can be achieved by implementing a smooth EOS in the sense that higher-order derivatives $\dd[n]{\epsilon}/\dd{p}^n$  are also smooth. This assumption means that the background geometry is also smooth enough, as noticed from the TOV equations \eqref{eq:TOV-eqs}. We will discuss the possible model of the EOS in \secref{sec:EOS}.

At first order in $\zeta_i$, the EFT corrections from different operators are decoupled from each other. The perturbed field equations resulting from each dimension-six term can be recast in the form
\begin{align}
    \kappa^2 T^{\rm (1)}_{\mu\nu} [\delta \epsilon_i, \delta p_i; \delta f_i, \delta g_i] 
    = G^{(1)}_{\mu\nu} \qty[\delta f_i, \delta g_i] 
    + r_N^4 H^{(i)}_{\mu\nu} [f_0, g_0],
\end{align}
where $T^{\rm (1)}_{\mu\nu}$ and $G^{(1)}_{\mu\nu}$ are the linearized energy-momentum tensor and Einstein tensor. 
By virtue of the spherical symmetry, the independent equations are schematically expressed as
\begin{align}
    &E^{(i)}_{tt} \qty[\delta g_i', \delta f_i, \delta \epsilon_i, \delta g_i , f_0, g_0, \epsilon_0, p_0]=0,
    \nn
    &E^{(i)}_{rr} \qty[\delta f_i', \delta f_i, \delta g_i, \delta p_i, f_0, g_0, \epsilon_0, p_0]=0,
    \nn
    &E^{(i)}_{\rm consv} \qty[\delta f_i', \delta f_i, \delta \epsilon_i, \delta p_i' , \delta p_i, f_0, g_0, \epsilon_0, p_0]=0.
    \label{eq:pertEOM}
\end{align}
The EFT corrections $H^{(i)}_{\mu\nu}$ bring in higher-order derivatives such as $\dd[6]{f_0}/\dd{r}^6, \dd[5]{g_0}/\dd{r}^5\cdots$ of the background geometry. The concrete covariant forms of these corrections are shown in \appref{sec:appEFT}. As the corrections generated by different cubic curvature terms are decoupled from each other at the linear level, their contributions can be evaluated separately. For the normalization parameter $r_N$, we will use $r_N = r_g / 10$ in numerical calculations.

Next, we derive the expressions for $\delta \epsilon_i, \delta p_i$ in terms of the metric perturbations. Since the EFT corrections do not spoil the static nature of the system, the perturbation of the fluid's four-velocity is still proportional to the timelike Killing vector. Using the normalization condition for an arbitrary timelike vector, its expression is fixed as 
\begin{align}
    \delta u^{(i)}_{\mu} = \qty{-\frac{1}{2} \frac{\delta f_i}{\sqrt{f_0}},0,0,0}.
\end{align}
For the assumed barotropic equation of state $\epsilon=\epsilon(p)$, the perturbations of the energy density and the pressure satisfy $p_0'\delta\epsilon_i=\epsilon_0'\delta p_i$. This implies that there exists a function $\delta F_i(r)$ such that
\begin{align}
    \delta\epsilon_i = \epsilon_0' \delta F_i(r), \quad
    \delta p_i = p_0' \delta F_i(r).
\end{align}
Substituting this into the perturbation of the conservation condition included in \eqref{eq:pertEOM}
\begin{align}
    (\epsilon_0+p_0) \delta\left[u^\alpha \nabla_\alpha u_\mu\right]+(\delta\epsilon_i+\delta p_i) u_0^\alpha \nabla_\alpha u_{0,\mu}+\nabla_\mu \delta p_i =0 ,
\end{align}
we obtain the first-order differential equation for $\delta F_i$, whose general solution is found to be
\begin{align}
    \delta F_i= \frac{C f_0}{f_0'} + \frac{\delta f_i}{f_0'},
\end{align}
where $C$ is an integration constant. As a result,
\begin{align}
    \delta\epsilon_i  
    = \frac{\epsilon_0'}{f_0'}  \qty(\delta f_i + Cf_0), \quad
    \delta p_i
    = \frac{p_0'}{f_0'} \qty(\delta f_i + Cf_0).
\end{align}
To parameterize the series of solutions by the background value of the central pressure $p_c = p_0(0)$, here we choose $C$ so that $\delta p_i$ vanishes at $r=0$. That is,
\begin{align}
    \delta\epsilon_i  
    = -\frac{\epsilon_0 + p_0}{2c_s^2 f_0}  \qty(\delta f_i - \frac{\delta f_i(0)}{f_0 (0)} f_0), \quad
    \delta p_i
    = -\frac{\epsilon_0 + p_0}{2f_0} \qty(\delta f_i - \frac{\delta f_i(0)}{f_0 (0)} f_0).
    \label{eq:pert_mat}
\end{align}
where $c_s^2 = \dd p /\dd\epsilon$ is the squared sound speed. We note that not only $\delta p_i$ but also $\delta\epsilon_i$ vanish at $r=0$ as a consequence of the assumed barotropic equation of state.

In the following, we assume that the background is smooth enough by choosing an appropriate EOS. Since the EFT corrections $H_{\mu\nu}^{(i)}$ contain the higher-order derivatives of the background solutions, solving the equations \eqref{eq:pertEOM} without any strategy would suffer serious numerical instabilities.
Instead, it is effective to reduce the order of derivatives of the EFT correction terms $H_{\mu\nu}^{(i)}$ by utilizing the background equations \eqref{eq:TOV-eqs}. This procedure leads to
\begin{align}
    H_{\mu\nu}^{(i)} 
    = H_{\mu\nu}^{(i)} 
    \qty[f_0(r), g_0(r), \dv[4]{\epsilon_0}{r}, \dots, \dv{\epsilon_0}{r}, \epsilon_0(r), p_0(r)].
\end{align}
Moreover, the radial derivatives of the energy density can be represented as the product of the zeroth-order quantities and the pressure derivatives by repeatedly using $\dd/\dd{r} = p_0' \cdot \dd/\dd{p_0}$ and \eqref{eq:TOV-eqs}. The higher-order derivatives of the EOS can be evaluated precisely, so that we can reduce the cause of numerical instabilities.
The perturbation equations \eqref{eq:pertEOM} are then symbolically written as
\footnote{Note that we have already solved the conservation condition to obtain \eqref{eq:pert_mat}.}
\begin{align}
    &E^{(i)}_{tt} \qty[\delta g_i'(r), \delta f_i(r), \delta g_i (r), f_0(r), g_0(r), \dv[4]{\epsilon_0}{p}, \dots, \dv{\epsilon_0}{p}, \epsilon_0(r), p_0(r)]=0,
    \nn
    &E^{(i)}_{rr} \qty[\delta f_i'(r), \delta f_i(r), \delta g_i (r), f_0(r), g_0(r), \dv[4]{\epsilon_0}{p}, \dots, \dv{\epsilon_0}{p}, \epsilon_0(r), p_0(r)]=0.
    \label{eq:pertEQ_reduced}
\end{align}

To specify the boundary conditions, we would like to first prepare the exterior solution for the metric perturbations.
In the vacuum region where $T_{\mu\nu} =0$ (thus $T^{(1)}_{\mu\nu}=0$), only $H_{\mu\nu}^{(1)}$ and $H_{\mu\nu}^{(2)}$ survive, while the others $H_{\mu\nu}^{(3)}, \dots, H_{\mu\nu}^{(8)}$ vanish, as they contain the background Ricci tensor or scalar, which are both vanishing outside the star (see \appref{sec:appEFT}). With the asymptotically flat condition $\delta f_i, \delta g_i \rightarrow 0\; (r\rightarrow \infty)$, the field equations \eqref{eq:pertEQ_reduced} in vacuum can be solved and give rise to 
\begin{align}
    &\delta f_1 
    = - \frac{2 \delta M_1}{r} + \frac{40r_N^4 M^3}{r^7}, \quad
    \delta g_1
    =  \frac{1}{\qty(1-2M/r)^2} \qty(
        \frac{2\delta M_1}{r}
        - \frac{216r_N^4 M^2}{r^6}
        + \frac{392r_N^4 M^3}{r^7}
    ),
    \\[5pt]
    &\delta f_2 
    = - \frac{2 \delta M_2}{r} 
    - \frac{48r_N^4 M^2}{r^6}
    + \frac{144r_N^4 M^3}{r^7}, \;
    \nn
    &\delta g_2
    =  \frac{1}{\qty(1-2M/r)^2} \qty(
        \frac{2\delta M_2}{r}
        - \frac{288r_N^4 M^2}{r^6}
        +\frac{528r_N^4 M^3}{r^7}
    ),
\end{align}
for $i=1,2$ and
\begin{align}
    \delta f_i = - \frac{2 \delta M_i}{r}, \quad
    \delta g_i = \frac{1}{\qty(1-2M/r)^2} \frac{2\delta M_i}{r},
\end{align}
for $i=3, \dots, 8$. The latter ones are nothing but the modification of the Schwarzschild metric with the mass correction $\zeta_i \delta M_i$. The consistent values of $\delta M_i$ are read out from $\delta g_i(r_s)$ with appropriate matching conditions at the surface. We note that these results agree with the previous results in \cite{deRham:2020ejn} where $\delta M_i$ is set to 0.

To solve the perturbations inside the stars, we first specify the boundary conditions. Under the current gauge (see Appendix~\ref{sec:appGAUGE}) in which the areal radius does not change even with perturbation, the regularity at the center requires that $g_{0}(r)+\delta g(r)$ be 1 at the origin. As $g_{0}(0)=1$, this condition implies 
\begin{align}
    \delta g_i(0)=0.
\end{align}
On the other hand, boundary conditions at the surface simply reflect the fact that perturbations are continuous across the surface. Thus, the interior and exterior solutions should satisfy the same algebraic relation. By eliminating $\delta M_i$ from the exterior solution above, we obtain 
\begin{align}
    &\delta f_1 (r_s)= 
    - \frac{f_0(r_s)}{g_0(r_s)} \delta g_1 (r_s)
    - \frac{216r_N^4 M^2}{r_s^6}
    + \frac{432r_N^4 M^3}{r_s^7}, \nn
    &\delta f_2 (r_s)= 
    - \frac{f_0(r_s)}{g_0(r_s)} \delta g_2 (r_s)
    - \frac{336r_N^4 M^2}{r_s^6}
    +\frac{672r_N^4 M^3}{r_s^7}, \nn
    &\delta f_i (r_s)= - \frac{f_0(r_s)}{g_0(r_s)} \delta g_i (r_s).
    \quad
    \qty(i=3,\dots,8)
\end{align}
Note that the value of the radius $r=r_s$ is unchanged from that obtained from the background solution in the current gauge. The value $\delta f_i(0)$ is fixed by matching to these boundary conditions at the surface, as $\delta f_i(r),\,\delta g_i(r)$ obey first-order ODEs.

\section{Reconsideration of the Equation of State}
\label{sec:EOS}

\begin{figure}[tp]%
  \begin{minipage}[t]{0.5\linewidth}%
    \centering%
    \includegraphics[keepaspectratio, width=0.95\linewidth]{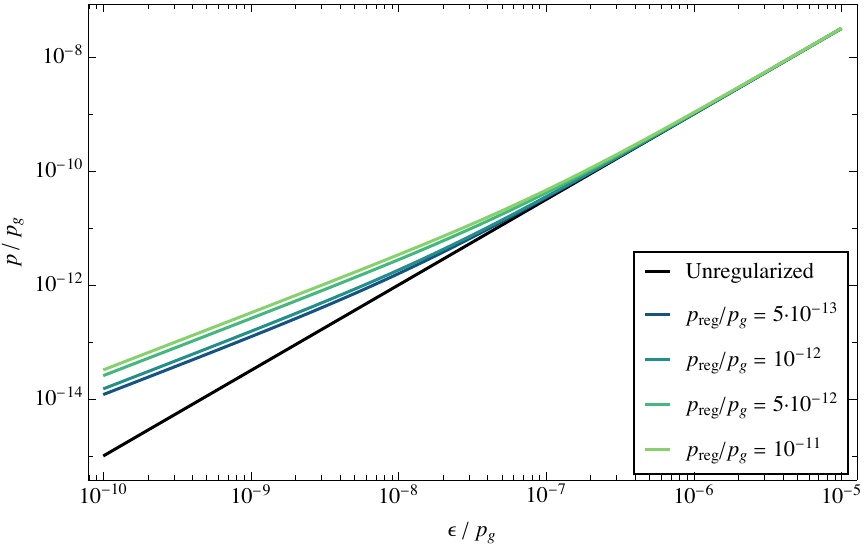}%
    \subcaption{Regularization dependence in $\epsilon$-$p$}%
    \label{fig:eos_reg}%
  \end{minipage}%
  \\[5pt]
  \begin{minipage}[t]{0.5\linewidth}%
    \centering%
    \includegraphics[keepaspectratio, width=0.95\linewidth]{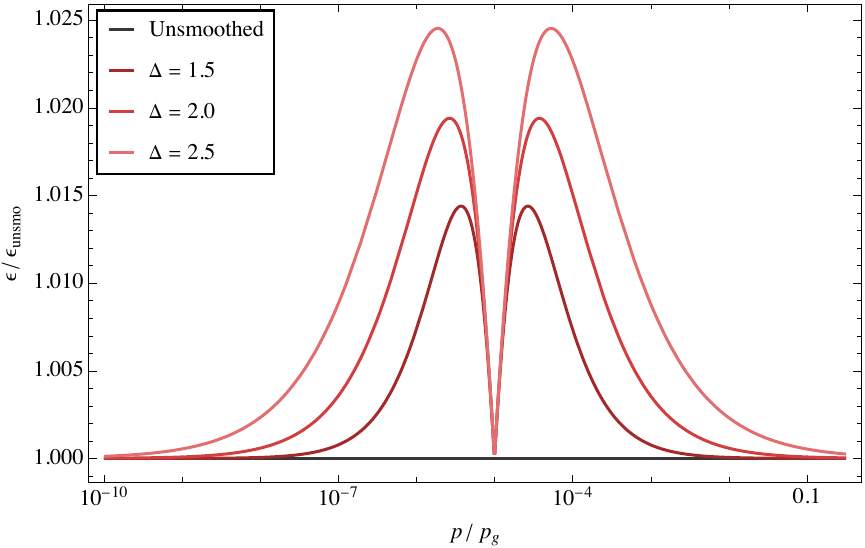}%
    \subcaption{Smoothing dependence in $\epsilon/\epsilon_{\rm unsmo}$}%
    \label{fig:eos_pw_reg1}%
  \end{minipage}%
  \begin{minipage}[t]{0.5\linewidth}%
    \centering%
    \includegraphics[keepaspectratio, width=0.95\linewidth]{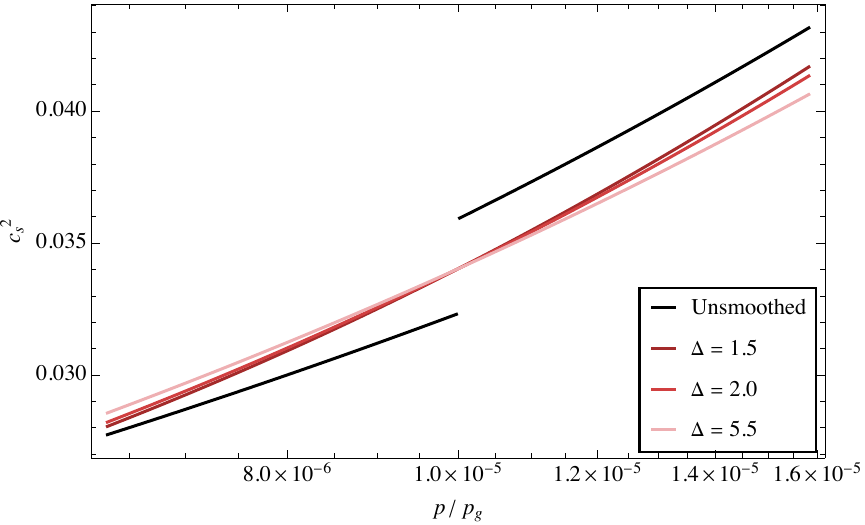}%
    \subcaption{Smoothing dependence in $c_s^2$}%
    \label{fig:eos_pw_reg2}%
  \end{minipage}%
  \caption{(a) Comparison of regularization dependence under the EOS \eqref{eq:EOSreg}. Fixed parameter values are taken from \eqref{eq:eos1_num}. (b), (c) Smoothing dependence in $\epsilon (p)$ normalized by unsmoothed value $\epsilon_{\rm unsmo} (p)$, and in the sound speed $c_s^2$, under the EOS \eqref{eq:eos_reg_pw}. Other fixed parameters are those in \eqref{eq:eos2_num}. The transition point is placed at $p_t = 10^{-5} p_g$. Here, $p_g$ is defined in (\ref{eq:def-epsilong-pg}).}
  \label{fig:EOS}
\end{figure}%

As for the matter content, we assume a perfect fluid with the specific EOS $\epsilon=\epsilon(p)$. Regarding the model of EOS, polytropic or piecewise polytropic-model EOSs are often used in the literature to probe the compact stars. However, these models may be unfavored in the present situation, since the higher derivatives of the metric introduce higher derivative terms of the EOS such as $\dd[4]{\epsilon}/\dd{p}^4$ that may diverge at the surface, or around the layer-transition points. 
Therefore,  we consider the following regularized form of the EOS
\begin{align}
    \epsilon (p) = \frac{1}{K^{\frac{1}{z}}}
    \qty[\qty(p+p_{\rm reg})^{\frac{1}{z}}
    - p_{\rm reg}^{\frac{1}{z}}],
    \label{eq:EOSreg}
\end{align}
where $z=1+1/n$ for the polytropic index $n$ 
\footnote{Here, we comment on the value of the polytropic index $n$. In general, a softer EOS corresponds to a larger index, e.g., $n=1.5-3.0$ for the electron gas and $n=0.5-1.0$ for the core of neutron stars. The typical background solution for harder EOSs shows a drastic decrease in pressure and energy density around the surface. Due to this behavior, the EFT corrections suffer from instabilities for harder EOS cases. Therefore, we focus on the EOS models which are soft in a lower-density region.}
, $K$ is the polytropic constant, and $p_{\rm reg}$ denotes a regularization parameter. As seen in \figref{fig:eos_reg}, this EOS is smooth enough as $p\rightarrow 0$,
\footnote{At low pressure, the regularized EOS approaches a linear relation between $\epsilon$ and $p$. The integral in \eqref{eq:ps-enth} then diverges logarithmically at its lower limit. Indeed, the convergence of this integral requires $\epsilon \sim A p^\alpha \; (0<\alpha<1)$ in the low-pressure limit, which means its derivatives diverge. We therefore measure the pseudo-enthalpy relative to a finite pressure cutoff and define the numerical radius by $p_0(r_s)=p_{\rm cut}$. We approximate the region beyond this radius by vacuum.}
and reduces to the usual polytropic type EOS for $p\gg p_{\rm reg}$. 

For the standard TOV equation in GR, we often use piecewise polytropic EOS models to approximate realistic EOS \cite{Read2008iy}. In this work, we have to reconsider this assumption, since a naive piecewise approach would yield divergent EFT corrections at the transition points. So we must smoothly interpolate between the two segments. One useful ansatz is
\begin{align}
    \epsilon(p) = S(p) \epsilon_{\rm low}(p) + (1-S(p)) \epsilon_{\rm high}(p),
    \label{eq:eos_reg_pw}
\end{align}
where $\epsilon_{low}$ and $\epsilon_{high}$ can be found in \eqref{eq:eos2_num} and the smoothing function is defined as
\begin{align}
    S(p) = \frac{1}{2} \qty(1-\tanh\qty(\frac{\log p/p_t}{\Delta})).
\end{align}
This function is unity for $p\ll p_t$, polynomial in $p-p_t$ for $p\simeq p_t$, and zero for $p \gg p_t$. Thus, it realizes the smooth transition within $\e^{-\Delta}p_t < p <\e^{\Delta}p_t$
\footnote{Using the logarithmic deviation rather than the absolute deviation, we can smooth out the EOS across several orders of magnitude}. 

We exhibit a comparison of smoothed and unsmoothed values $\epsilon(p)/\epsilon_{\rm unsmo}$ in \figref{fig:eos_pw_reg1}. Note that $\epsilon$ and $p$ are flipped from usual EOS plots. This figure thus means that this smoothing makes the EOS softer as $\Delta$ around the transition point $p_t$.
\figref{fig:eos_pw_reg2} shows how this smoothing affects the sound speed $c_s^2 = \dd{p}/\dd{\epsilon}$. It is noteworthy that the sound speed becomes continuous and varies more smoothly as $\Delta$ increases, whereas the one associated with the step-function (black line) is discontinuous. The field equations \eqref{eq:pertEOM} for EFT corrections include higher-order derivatives of the EOS, making this prescription essential.
\footnote{We note that in fact $S(p)$ introduces possible non-integer power term in low-pressure expansion of $\epsilon$ as
\begin{align*}
    \epsilon = A_1 p + A_\Delta p^{\alpha} + A_2 p^2 + \cdots,
    \quad \qty(\alpha = \frac{2}{\Delta} + \frac{1}{z_{\rm high}})
\end{align*}
with constants $A_i, A_{\Delta}$ composed of the parameters in the EOS. This means that this EOS model itself is not a $C^{\infty}$ function at this limit. However, we can show that the radial derivatives $\dd[n]{\epsilon}/\dd[n]{r}$ is continuous if $\alpha >1$, since from the conservation in \eqref{eq:TOV-eqs} the radial derivative under this EOS can be expressed as 
\begin{align*}
    \dv{r} \sim - \frac{ f'_0}{2f_0}(1+ A_1 ) p \dv{p},
\end{align*}
which does not change the power in the series.
}

We note here that the polytropic ansatz underlying \eqref{eq:EOSreg} and \eqref{eq:eos_reg_pw} relates the pressure to the total energy density $\epsilon$, rather than to the rest-mass energy density as in the conventional polytropic prescription. We make this choice for convenience in implementing the surface regularization and the smoothed interpolation between different polytropic segments discussed above. In the nonrelativistic limit, where the internal-energy contribution is negligible and the total energy density coincides with the rest-mass one, our prescription reduces to a regularization and smoothing of the conventional piecewise-polytropic EOS. Away from this limit, however, the two prescriptions generally define different barotropic EOS families.

Our primary aim in this paper is to investigate the deformation of stellar solutions induced by modifications of the gravitational interaction, with the matter EOS held fixed. For this purpose, the above assumption amounts to a choice of phenomenological parametrization of the barotropic relation $\epsilon=\epsilon(p)$. The matter conservation law
$\nabla^\mu T^{\rm mat}_{\mu\nu}=0$ remains satisfied:
it is incorporated in the background equations \eqref{eq:TOV-eqs} and in the first-order fluid perturbations \eqref{eq:pert_mat}. Thus, although our EOS models differ from conventional rest-mass-based polytropes, they provide a consistent matter description at the level of the gravitational field equations and perfect-fluid conservation laws employed here.

\section{Numerical Results}
\label{sec:results}

\subsection{Summary of the system}

Before presenting the numerical results, we briefly summarize the 
boundary-value problems solved in this section.
For each prescribed central pressure $p_c$, we introduce the pseudo-enthalpy \eqref{eq:ps-enth} such that the stellar center and surface correspond to $h=h_c(p_c)$ and $h=0$, respectively. For matter variables, numerical values are normalized by $p_g$ defined in (\ref{eq:def-epsilong-pg}). We numerically perform this integral with the lowest boundary cutoff $p_{\rm cut}=10^{-23.5} p_g$, which gives the finite lowest boundary $h_{\rm cut} \ll h_c(p_c)$ for the domain of $h$.
Once the EOS is specified, $p_0(h)$ is obtained by inverting $h(p)$ with $\epsilon_0(h)=\epsilon_0[p_0(h)]$. 
We recall that in terms of $h$, the background equations are then written as
\begin{align}
    \dv{m_0}{h}
    &=
    \frac{1}{2}\kappa^2r^2\epsilon_0\dv{r}{h},
    \quad
    \dv{r}{h}
    =
    -\frac{2r(r-2m_0)}
    {2m_0+\kappa^2r^3p_0}.
\end{align}
The boundary conditions are $r(h_c)=0, \; m_0(h_c)=0$
at the center, and $r(h_{\rm cut})=r_s,\; m_0(h_{\rm cut})=M$ at the surface are determined by the solution.
By rewriting the background equations with pseudo-enthalpy, the system for the background geometry reduces to the single boundary-value problem with a fixed integration domain, and we can identify where the pressure vanishes more precisely.

After reconstructing the background quantities as functions of the areal radius $r$
\footnote{We use $r$ as integration variable here, since $h$ may complicate the perturbed equations. Now the integration range is fixed as $0\leq r \leq r_s$ so that we can integrate relatively easily even with $r$.}, 
we solve the EFT perturbation equations on 
$0\leq r\leq r_s$. At linear order, the contribution from each dimension-six operator can be treated independently. After order reduction using the background equations and rewriting matter perturbation as \eqref{eq:pert_mat}, the independent field equations take the form
\begin{align}
    &G^{(1)}_{tt}  
    = \kappa^2 T^{\rm (1)}_{tt} 
    - r_N^4 H^{(i)}_{tt},
    \quad
    G^{(1)}_{rr}  
    = \kappa^2 T^{\rm (1)}_{rr} 
    - r_N^4 H^{(i)}_{rr}.
\end{align}
Regularity at the center and matching to the asymptotically flat 
exterior solution impose
\begin{align}
    \delta g_i(0)&=0,
    \quad
    \delta f_i(r_s)
    =
    -\frac{f_0(r_s)}{g_0(r_s)}
    \delta g_i(r_s)
    +\mathcal{C}_i(M,r_s),
\end{align}
where
\begin{align}
    \mathcal{C}_i(M,r_s)
    =
    \begin{cases}
        \displaystyle
        -\frac{216r_N^4M^2}{r_s^6}
        +\frac{432r_N^4M^3}{r_s^7},
        & i=1,\\[7pt]
        \displaystyle
        -\frac{336r_N^4M^2}{r_s^6}
        +\frac{672r_N^4M^3}{r_s^7},
        & i=2,\\[7pt]
        0,
        & i=3,\ldots,8.
    \end{cases}
\end{align}
These surface conditions also determine the mass correction 
$\delta M_i$ through the corresponding exterior solution.
Thus, the metric perturbations are obtained as a two-point boundary-value problem in the areal radius $r$.

In addition to the metric and matter perturbations, we compute the fluid and the EFT-interaction contributions in the mass-function correction $\delta m_i$ \eqref{eq:deltaM}
\begin{align}
    &\delta m_{\mathrm{flu}, i}(r) \coloneqq
    \frac{\kappa^2}{2} \int^{r}_0 \dd{r'} r^{\prime 2} \delta \epsilon_{i}(r'),
    \\
    &\delta m_{H, i}(r) 
    \coloneqq \delta m_i - \delta m_{\mathrm{flu}, i}(r)
    = \frac{r_N^4}{2} \int^{r}_0 \dd{r'} r^{\prime 2} H^{(i)t}_{t}(r'),
\end{align}
respectively, to discuss how each EFT operator works in the interior of stars. We note that the slope of these functions reflects the positivity/negativity of the corresponding part of the effective energy density. The local minimum or maximum of each mass function indicates sign-flips in each energy density.

Because the perturbation equations depend on derivatives of the EOS up to fourth order, we assume a smooth barotropic relation $\epsilon=\epsilon(p)$,
whose radial derivatives remain regular both at the surface and across any transition region. The two EOS models mainly employed below are specified as follows.
\begin{align}
    \text{EOS-1:}\quad
    &\epsilon (p)
    =\frac{1}{K^{\frac{1}{z}}}
    \qty[
        \qty(p+p_{\rm reg})^{\frac{1}{z}}
        -p_{\rm reg}^{\frac{1}{z}}
    ],
    \quad
    \qty(
        z=\frac{3}{2},\;
        K=1,\;
        p_{\rm reg}=5\times10^{-13}p_g
    ),
    \label{eq:eos1_num}
    \\[5pt]
    \text{EOS-2:}\quad
    &\epsilon(p)
    =  S(p)\epsilon_{\rm low}(p)
    +\qty[1-S(p)]\epsilon_{\rm high}(p),
    \nn
    &\epsilon_{\rm low}(p)
    =\frac{1}{K^{\frac{1}{z}}}
    \qty[
        \qty(p+p_{\rm reg})^{\frac{1}{z}}
        -p_{\rm reg}^{\frac{1}{z}}
    ],
    \quad
    \qty(
        z=\frac{3}{2},\;
        K=1,\;
        p_{\rm reg}=5\times10^{-13}p_g
    ),
    \nn
    &\epsilon_{\rm high}(p)
    = \qty(\frac{p}{K_{\rm high}})^{\frac{1}{z_{\rm high}}},
    \quad
    \qty(
        z_{\rm high}=1+\frac{1}{n_{\rm high}}=\frac{5}{3}\;
    ),
    \nn
    &S(p)
    =\frac{1}{2}
    \qty[
        1-\tanh\qty(
            \frac{\log (p/p_t)}{\Delta}
        )
    ],
    \quad
    \qty(
        p_t=10^{-5}p_g,\;
        \Delta=1.5
    )
    \label{eq:eos2_num}
\end{align}
where $K_{\rm high}$ is fixed via the condition $\epsilon_{\rm low}(p_t) = \epsilon_{\rm high}(p_t)$. We performed symbolic tensor calculations and numerical computations in Mathematica \cite{Mathematica} with packages \texttt{xAct} \cite{xAct,xPerm}, \texttt{xTras} \cite{xTras}, and \texttt{xPert} \cite{xPert}.

\subsection{Background solution}

\begin{figure}[tp]%
  \begin{minipage}[t]{0.5\linewidth}%
    \centering%
    \includegraphics[keepaspectratio, width=0.95\linewidth]{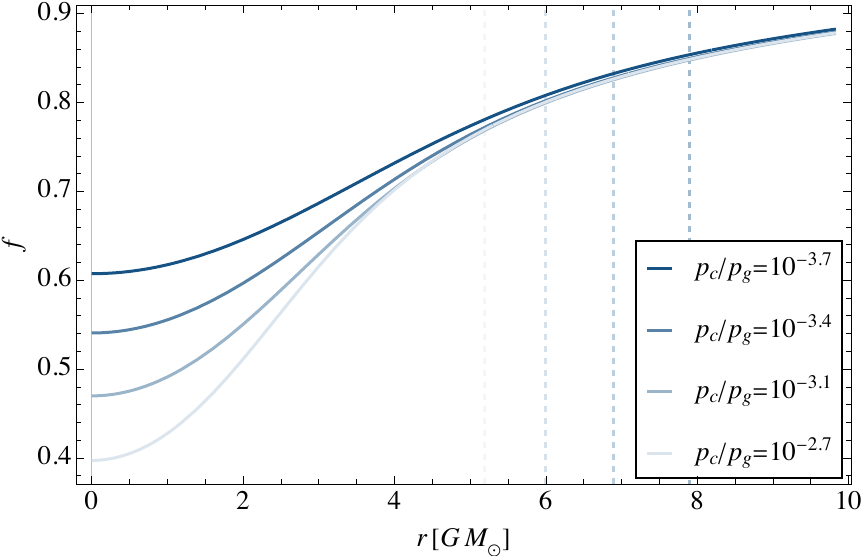}
    \subcaption{Metric component $f(r)$}%
    \label{fig:f_wopw}%
  \end{minipage}%
  \begin{minipage}[t]{0.5\linewidth}%
    \centering%
    \includegraphics[keepaspectratio, width=0.95\linewidth]{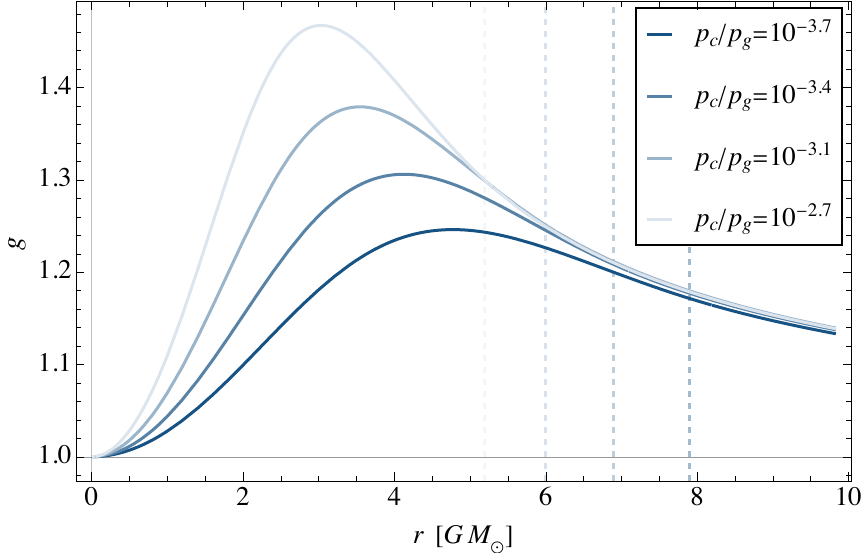}%
    \subcaption{Metric component $g(r)$}%
    \label{fig:g_wopw}
  \end{minipage}%
  \\[5pt]
  \begin{minipage}[t]{0.5\linewidth}%
    \centering%
    \includegraphics[keepaspectratio, width=0.95\linewidth]{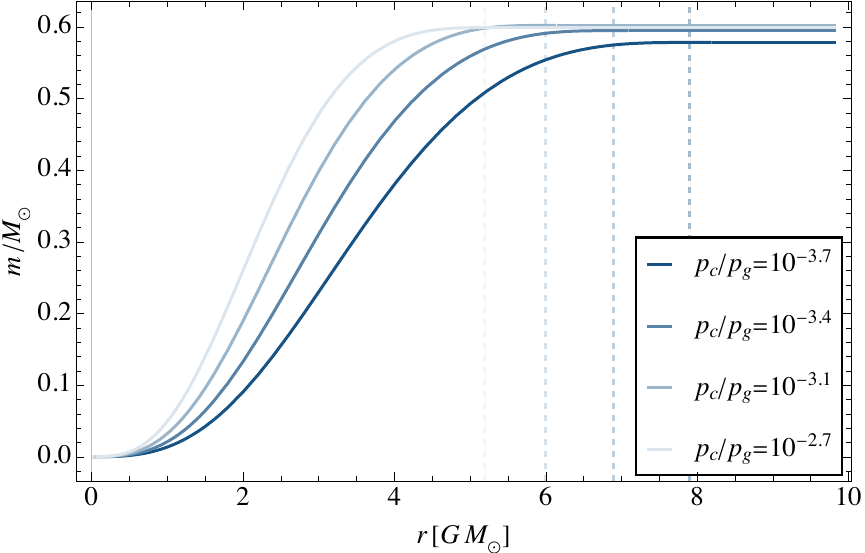}%
    \subcaption{Mass function $m(r)$}%
    \label{fig:m_wopw}%
  \end{minipage}%
  \begin{minipage}[t]{0.5\linewidth}%
    \centering%
    \includegraphics[keepaspectratio, width=0.95\linewidth]{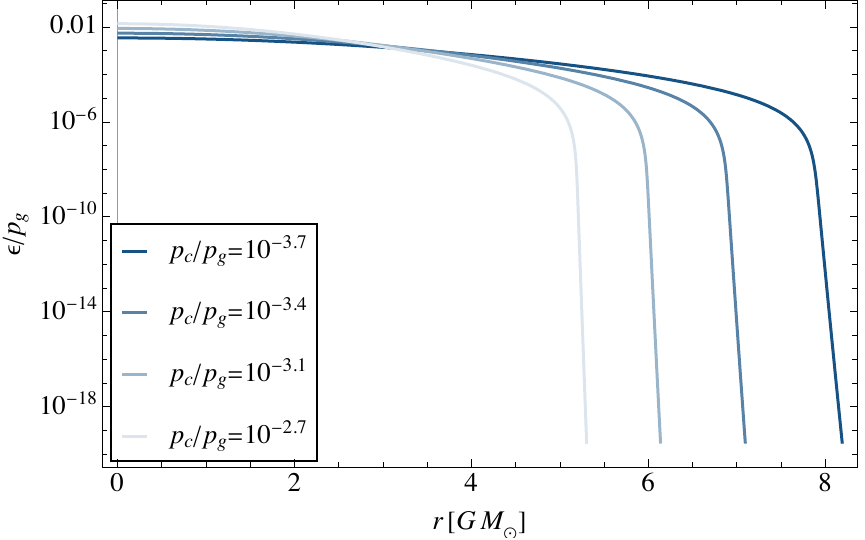}%
    \subcaption{Total energy density $\epsilon(r)$}%
    \label{fig:eps_wopw}%
  \end{minipage}%
  \\[5pt]
  \begin{minipage}[t]{0.5\linewidth}%
    \centering%
    \includegraphics[keepaspectratio, width=0.95\linewidth]{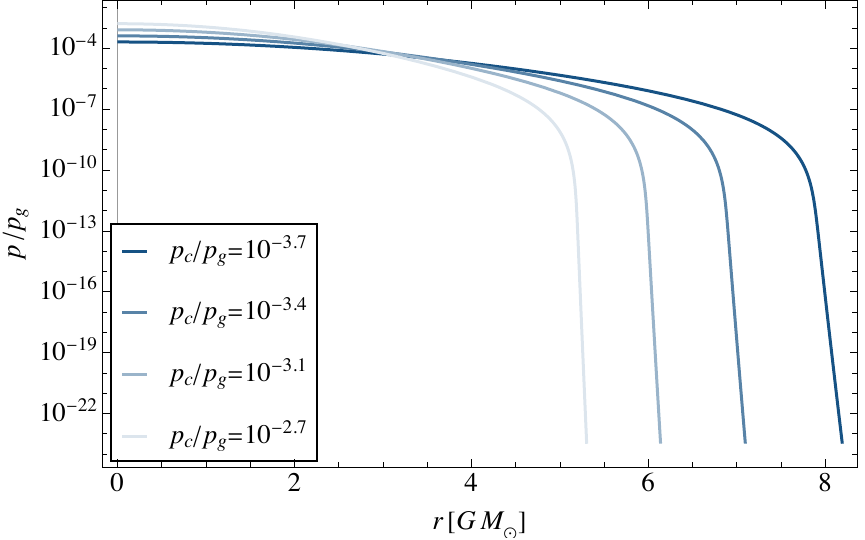}%
    \subcaption{Pressure $p(r)$}%
    \label{fig:p_wopw}%
  \end{minipage}%
  \caption{
    Background solutions with the regularized EOS-1 \eqref{eq:eos1_num}. Lighter color means higher central pressure.
  }
  \label{fig:sol_wopw}
\end{figure}%

\begin{figure}[tp]%
  \begin{minipage}[t]{0.5\linewidth}%
    \centering%
    \includegraphics[keepaspectratio, width=0.95\linewidth]{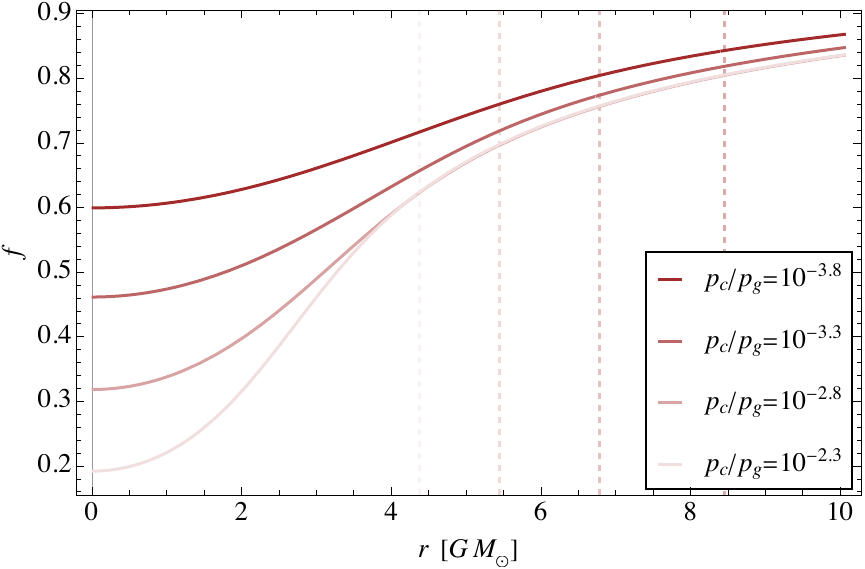}
    \subcaption{$f(r)$}%
    \label{fig:f_pw}%
  \end{minipage}%
  \begin{minipage}[t]{0.5\linewidth}%
    \centering%
    \includegraphics[keepaspectratio, width=0.95\linewidth]{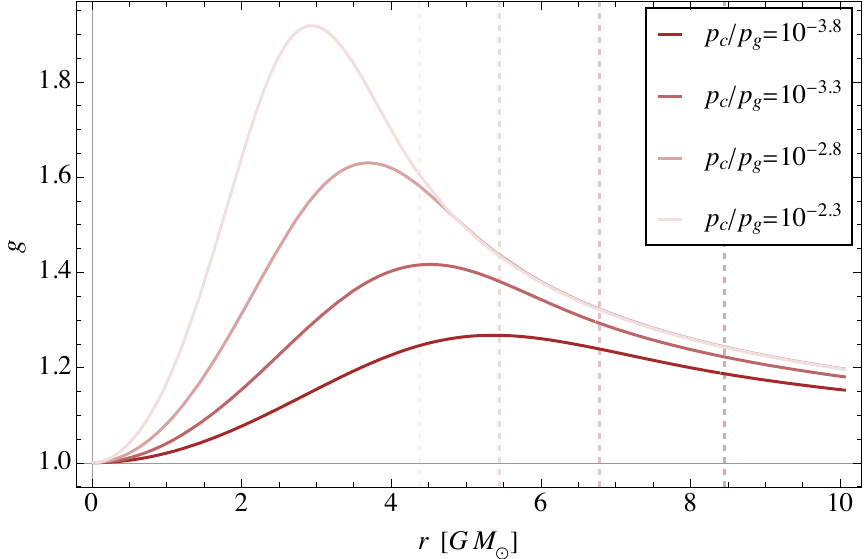}%
    \subcaption{$g(r)$}%
    \label{fig:g_pw}
  \end{minipage}%
  \\[5pt]
  \begin{minipage}[t]{0.5\linewidth}%
    \centering%
    \includegraphics[keepaspectratio, width=0.95\linewidth]{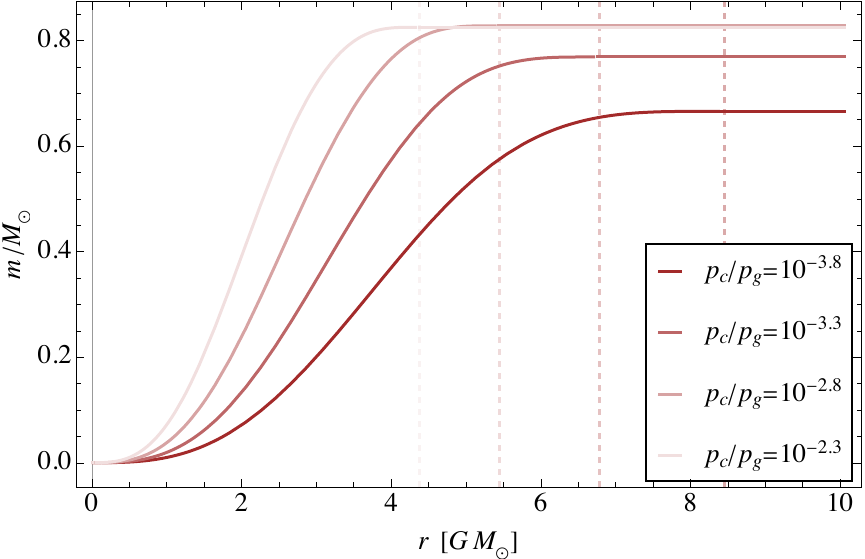}%
    \subcaption{$m(r)$}%
    \label{fig:m_pw}%
  \end{minipage}%
  \begin{minipage}[t]{0.5\linewidth}%
    \centering%
    \includegraphics[keepaspectratio, width=0.95\linewidth]{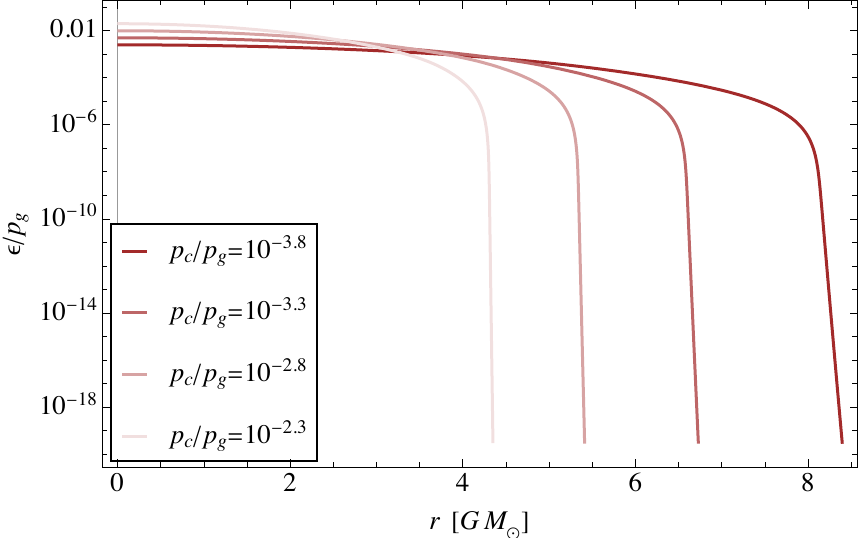}%
    \subcaption{$\epsilon(r)$}%
    \label{fig:eps_pw}%
  \end{minipage}%
  \\[5pt]
  \begin{minipage}[t]{0.5\linewidth}%
    \centering%
    \includegraphics[keepaspectratio, width=0.95\linewidth]{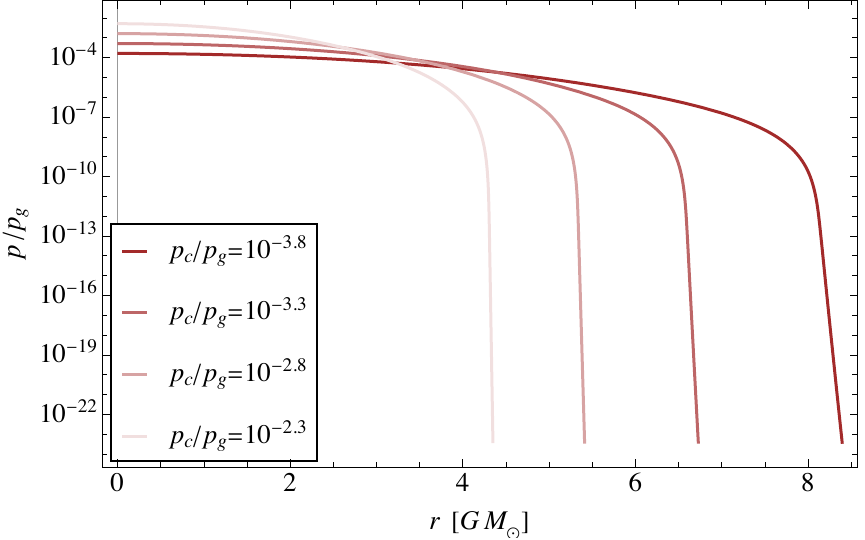}%
    \subcaption{$p(r)$}%
    \label{fig:p_pw}%
  \end{minipage}%
  \caption{
    Background solutions with the smoothed-piecewise EOS-2 \eqref{eq:eos2_num}. Lighter color means higher central pressure.
  }
  \label{fig:sol_pw}
\end{figure}%

\noindent
\textbf{Profile of background solutions.  }
\figref{fig:sol_wopw} and \figref{fig:sol_pw} show the radial profiles of the background solutions obtained with EOS-1 and EOS-2, respectively. For both EOSs, increasing the central pressure raises the central energy density and compresses the matter distribution into a smaller stellar radius. Correspondingly, the mass function rises more steeply in the interior and reaches its asymptotic value at a smaller radius. The total gravitational mass increases only moderately and tends to saturate over the range shown, whereas the decrease in the stellar radius is sharper. The resulting configurations therefore become increasingly compact as $p_c$ is increased. This behavior is also reflected in the metric profiles: the central value of $f_0$ decreases, while the maximum of $g_0$ becomes higher and shifts inward, indicating an increasing gravitational redshift and a 
stronger deformation of the interior geometry. Outside the stellar surface, the mass function becomes constant, and the metric functions smoothly approach the corresponding Schwarzschild profiles.

The same qualitative behavior is found for the regularized polytropic EOS-1 in \figref{fig:sol_wopw} and the smoothed-piecewise EOS-2 in \figref{fig:sol_pw}, although the quantitative profiles differ.
At approximately matched central pressures, EOS-2 generally yields a larger asymptotic mass within a comparable radial size, leading to a smaller central value of $f_0$ and a more pronounced peak in $g_0$.

\begin{figure}[tp]%
  \begin{minipage}[t]{0.5\linewidth}%
    \centering%
    \includegraphics[keepaspectratio, width=0.95\linewidth]{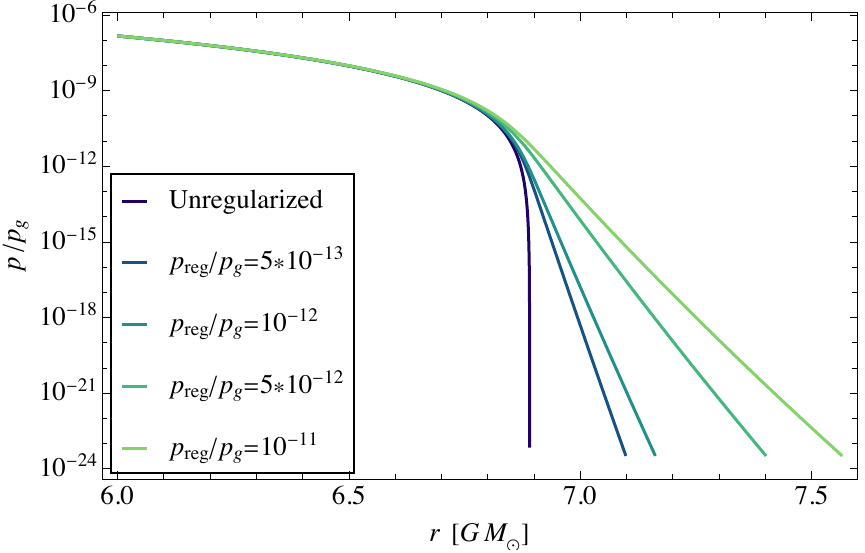}%
    \subcaption{$p(r)$}%
    \label{fig:p_wopw_reg}%
  \end{minipage}%
  \begin{minipage}[t]{0.5\linewidth}%
    \centering%
    \includegraphics[keepaspectratio, width=0.95\linewidth]{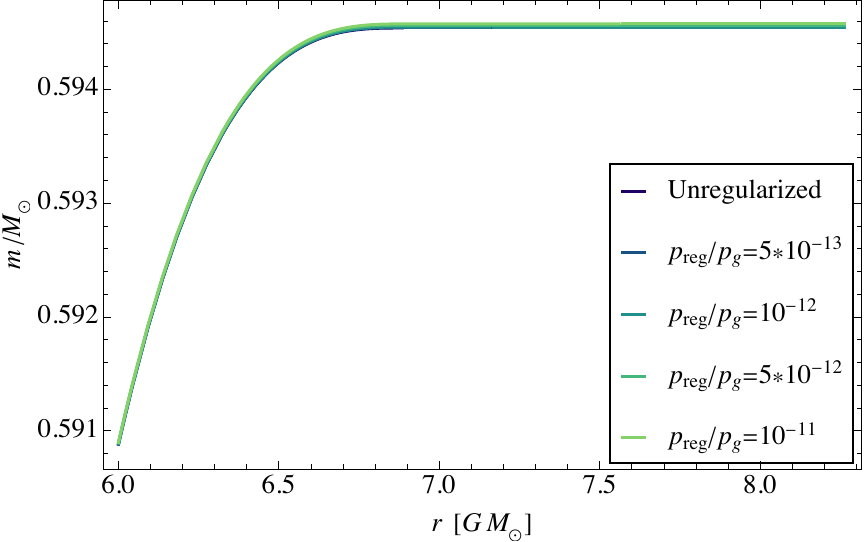}%
    \subcaption{$m(r)$}%
    \label{fig:m_wopw_reg}
  \end{minipage}%
  \\[5pt]
  \begin{minipage}[t]{0.5\linewidth}%
    \centering%
    \includegraphics[keepaspectratio, width=0.95\linewidth]{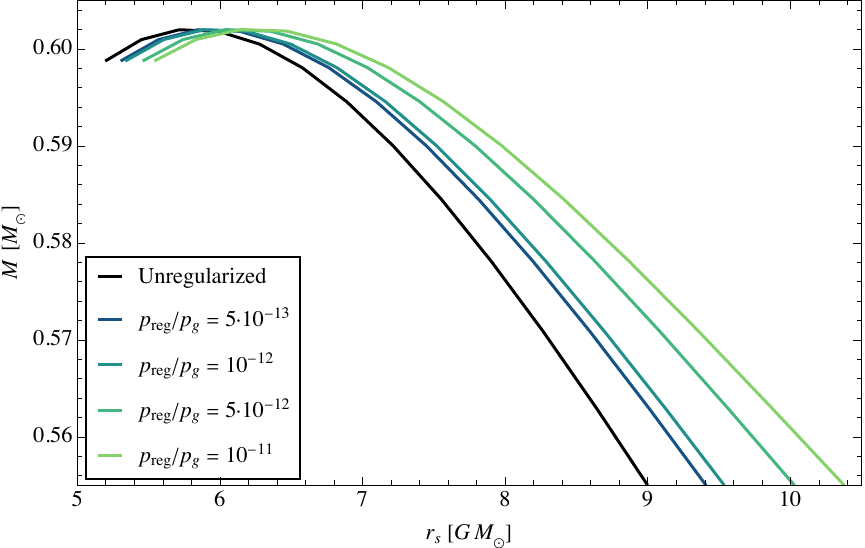}%
    \subcaption{M-R relation}%
    \label{fig:MR_reg}%
  \end{minipage}%
  \begin{minipage}[t]{0.5\linewidth}%
    \centering%
    \includegraphics[keepaspectratio, width=0.95\linewidth]{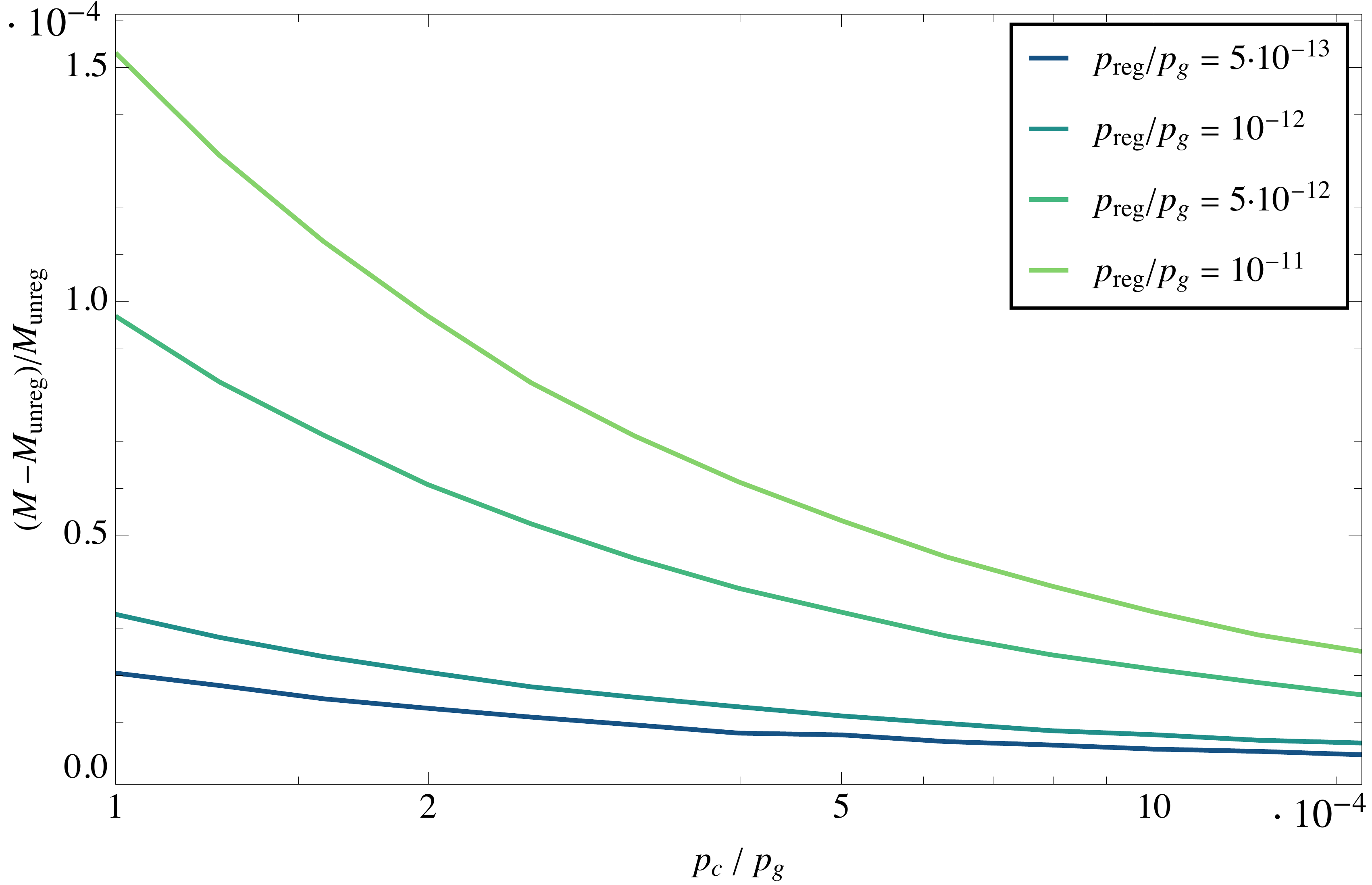}%
    \subcaption{Mass correction vs. central pressure}%
    \label{fig:dMvP_reg}%
  \end{minipage}%
  \caption{(a), (b): Comparison of the background solutions with varying $p_{\rm reg}$ in the EOS-1 \eqref{eq:eos1_num}. The central pressure of all solutions is $p_c/p_g=10^{-3.4}$. (c), (d): Influence on the mass-radius relation and fractional change in stellar mass. Brighter colors correspond to those with larger $p_{\rm reg}$. 
  }
  \label{fig:sol_wopw_reg}
\end{figure}%
\begin{figure}[tp]%
  \begin{minipage}[t]{0.5\linewidth}%
    \centering%
    \includegraphics[keepaspectratio, width=0.95\linewidth]{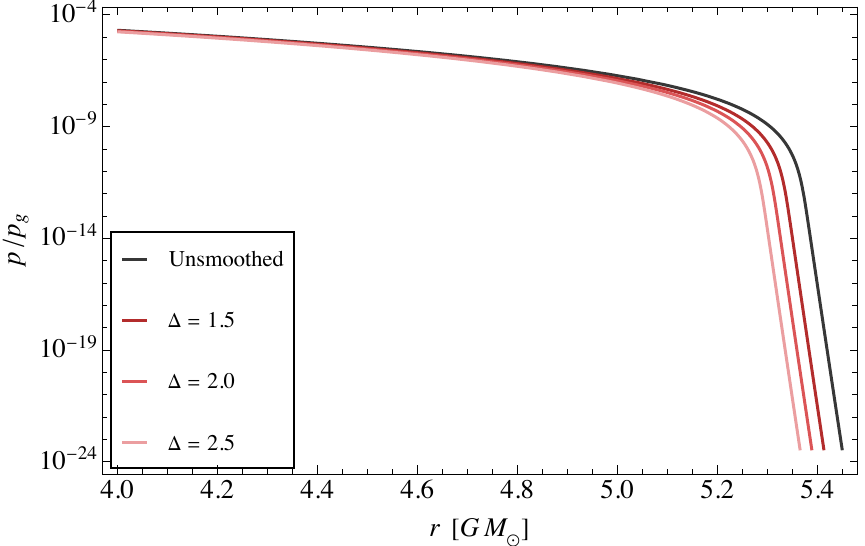}%
    \subcaption{$p(r)$}%
    \label{fig:p_pw_reg}%
  \end{minipage}%
  \begin{minipage}[t]{0.5\linewidth}%
    \centering%
    \includegraphics[keepaspectratio, width=0.95\linewidth]{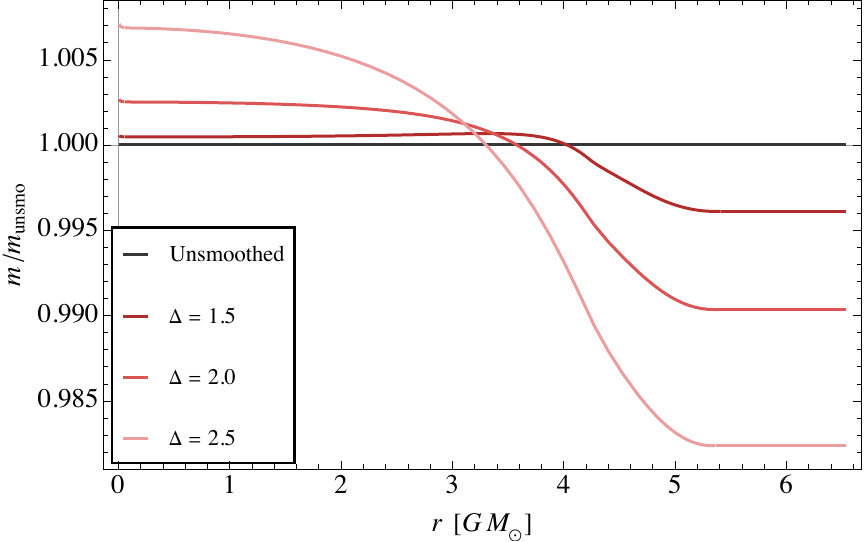}%
    \subcaption{$m(r)/m_{\rm unsmo}(r)$}%
    \label{fig:m_pw_reg}%
  \end{minipage}%
  \\
  \begin{minipage}[t]{0.5\linewidth}%
    \centering%
    \includegraphics[keepaspectratio, width=0.95\linewidth]{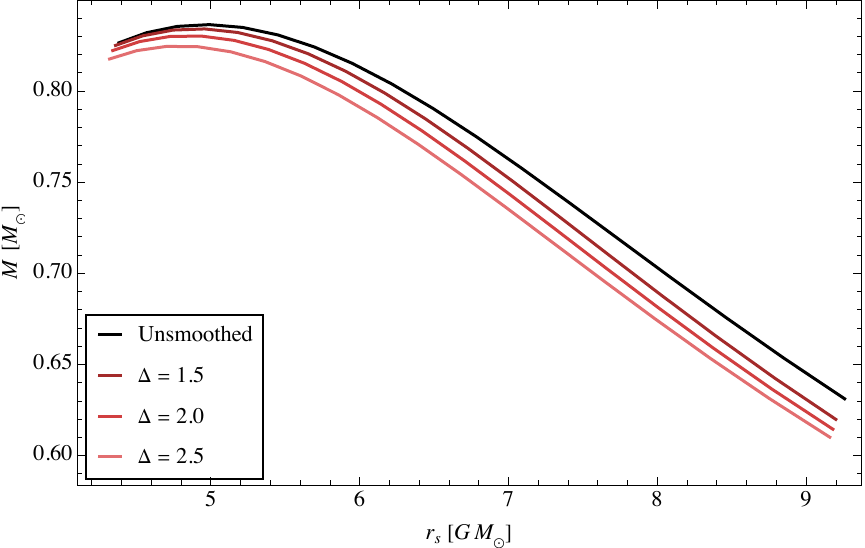}%
    \subcaption{M-R relation}%
    \label{fig:MR_pwreg}%
  \end{minipage}%
  \begin{minipage}[t]{0.5\linewidth}%
    \centering%
    \includegraphics[keepaspectratio, width=0.95\linewidth]{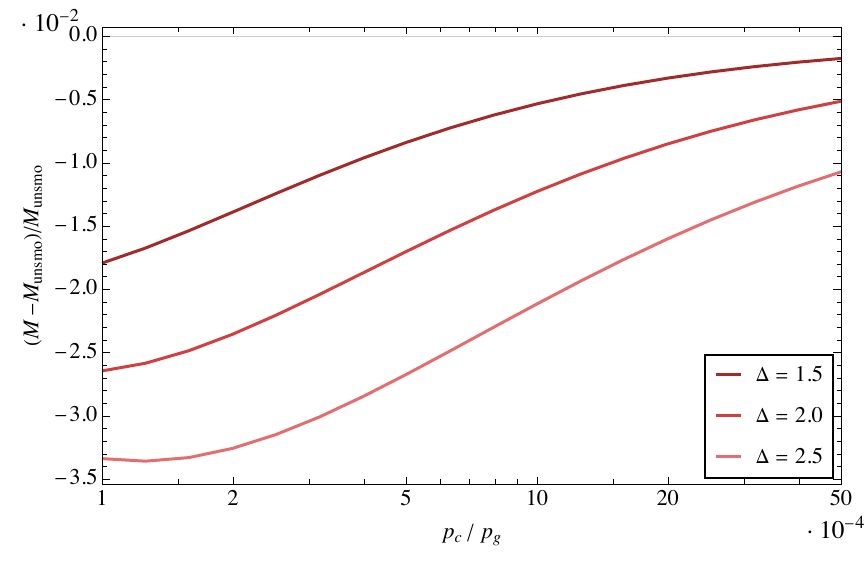}%
    \subcaption{Mass correction}%
    \label{fig:dMvP_pwreg}%
  \end{minipage}%
  \\
  \begin{minipage}[t]{0.5\linewidth}%
    \centering%
    \includegraphics[keepaspectratio, width=0.95\linewidth]{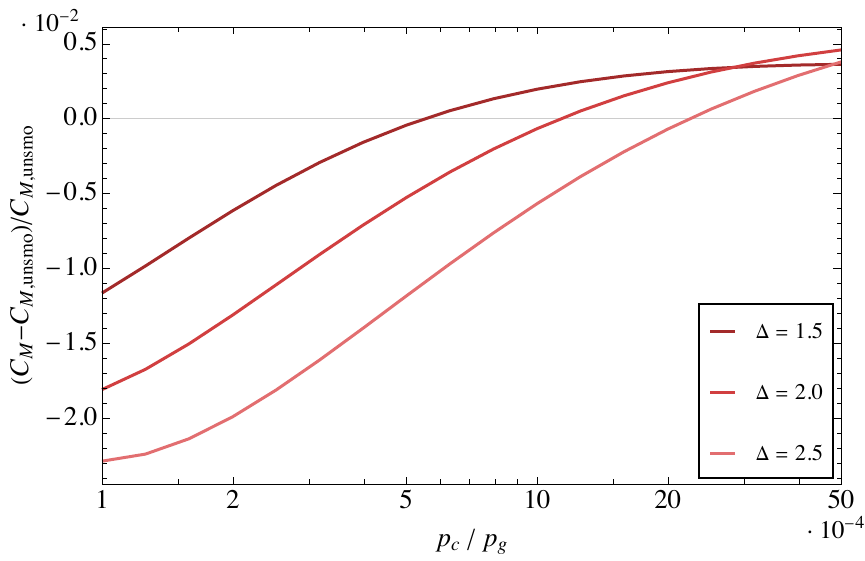}%
    \subcaption{Compactness correction}%
    \label{fig:dCvP_pwreg}%
  \end{minipage}%
  \caption{(a), (b): The background solutions with varying smoothness $\Delta$ of the transition in the smoothed-piecewise EOS-2 \eqref{eq:eos2_num}. 
  The central pressure of all solutions is $p_c=10^{-2.8} p_g$. (c), (d), (e): Influences on the mass-radius relation, fractional change in stellar mass and compactness $C_M = M/r_s$. Brighter color lines correspond to those with larger $\Delta$. Note that $p_t=10^{-5}p_g$ here.
  }
  \label{fig:sol_pw_reg}
\end{figure}%

\vskip\baselineskip
\noindent
\textbf{Regularization dependence.}
\figref{fig:sol_wopw_reg} shows how surface regularization affects the matter profiles and the background geometry in quite different ways. In the pressure profile \figref{fig:p_wopw_reg}, as $p_{\rm reg}$ is increased, the pressure slope is softened in the crust region and develops a more extended tail. Consequently, when the stellar surface is operationally defined by a fixed pressure threshold, the inferred radius depends strongly on $p_{\rm reg}$, resulting in the visible $GM_\odot$-order displacement in the mass-radius curves \figref{fig:MR_reg}. 

By contrast, \figref{fig:m_wopw_reg} illustrates that the mass function $m(r)$ at fixed central pressure almost overlaps and converges to nearly identical total masses. Indeed, the fractional change $(M-M_{\rm unreg})/M_{\rm unreg}$ in \figref{fig:dMvP_reg} remains of order $\sim 10^{-4}$ or smaller throughout the range considered. Although not shown here, we have confirmed that the metric components also exhibit the same order of magnitude of deviation as the mass function. This fact indicates that the regularized outer layer has a negligible effect on the background geometry. 

These behaviors can be understood from the fact that the regularization mainly modifies the low-pressure outermost layer of the star. It therefore appreciably shifts the surface radius $r_s$, numerically defined here by $p(r_s)\leq 10^{-23.5}p_g$, while producing only a small change in the total mass because this layer contains little matter.

Thus, the central pressure $p_c$ or the total background mass provides a more robust characterization of stellar configurations than the radius or compactness. Given the weak dependence of the background mass on the regularization, we neglect this dependence in the subsequent analysis of EFT corrections to the gravitational mass.

\figref{fig:sol_pw_reg} illustrates how the smoothing width $\Delta$ of the piecewise EOS \eqref{eq:eos2_num} affects the equilibrium stellar properties. At fixed central pressure $p_c$, increasing $\Delta$ reduces both the stellar mass $M$ and the radius $r_s$ by up to a few percent relative to their unsmoothed counterparts (\figref{fig:p_pw_reg}--\ref{fig:dMvP_pwreg}). The fractional change in the compactness $C_M=M/r_s$, however, changes sign along the stellar sequence, as shown in \figref{fig:dCvP_pwreg}. For configurations with relatively low central pressures, $p_c \gtrsim p_t$, the fractional decrease in mass exceeds that in radius, rendering the stars less compact. For configurations with higher central pressures, $p_c \gg p_t$, the opposite occurs, resulting in slightly more compact stars.

These behaviors can be understood in terms of the effective softening of the EOS induced by the smoothing procedure (see also \figref{fig:eos_pw_reg1}). The smoothing softens the EOS in a region around $p=p_t$ with a characteristic width $\sim \e^{\Delta}$, causing the corresponding constant-pressure surfaces to move inward. For configurations with $p_c \gtrsim p_t$, the softening extends into the central region, reducing the size of the dense stellar core, which accounts for a substantial fraction of the stellar mass. Consequently, the fractional reduction in mass dominates over that in radius, leading to a decrease in compactness. In contrast, for configurations with $p_c \gg p_t$, the softening primarily affects the outer layers of the star, leaving the core largely unchanged. As a result, the fractional reduction in radius exceeds that in mass, leading to an increase in compactness.

The smoothing-induced changes in the stellar properties can reach several percent, indicating a non-negligible impact on the equilibrium stellar structure. These effects reflect the physical assumptions underlying the EOS profile rather than merely the technical details of its implementation. The value of $\Delta$ should therefore be chosen based on the underlying physics or the accuracy required in fitting a realistic EOS.

\subsection{EFT corrections}

\begin{figure}[tp]%
  \begin{minipage}[t]{0.7\linewidth}%
    \centering%
    \includegraphics[keepaspectratio, width=\linewidth]{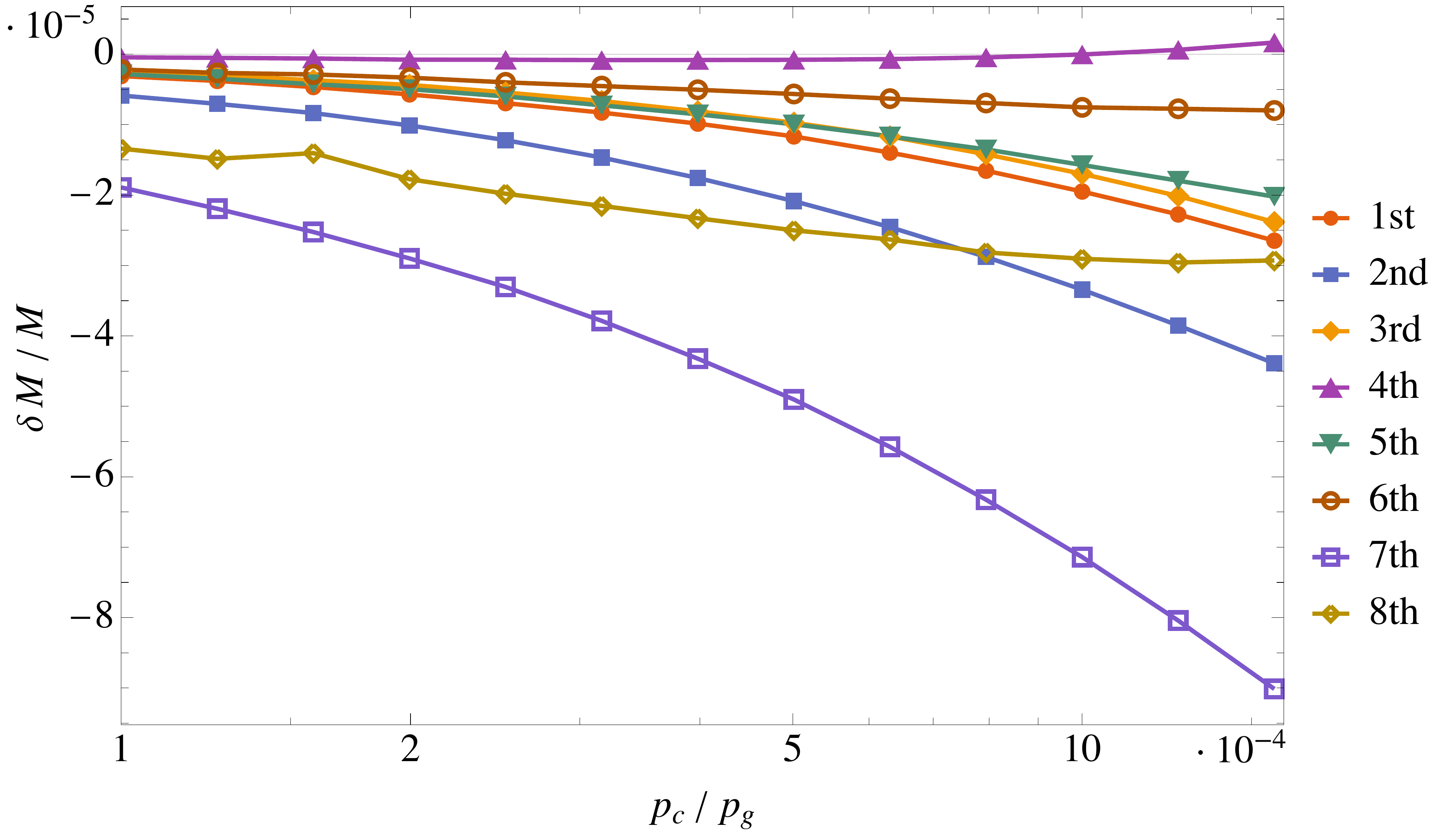}%
    \subcaption{with EOS-1}%
    \label{fig:EFTcorr_eos1}%
  \end{minipage}
  \\
  \begin{minipage}[t]{0.7\linewidth}%
    \centering%
    \includegraphics[keepaspectratio, width=\linewidth]{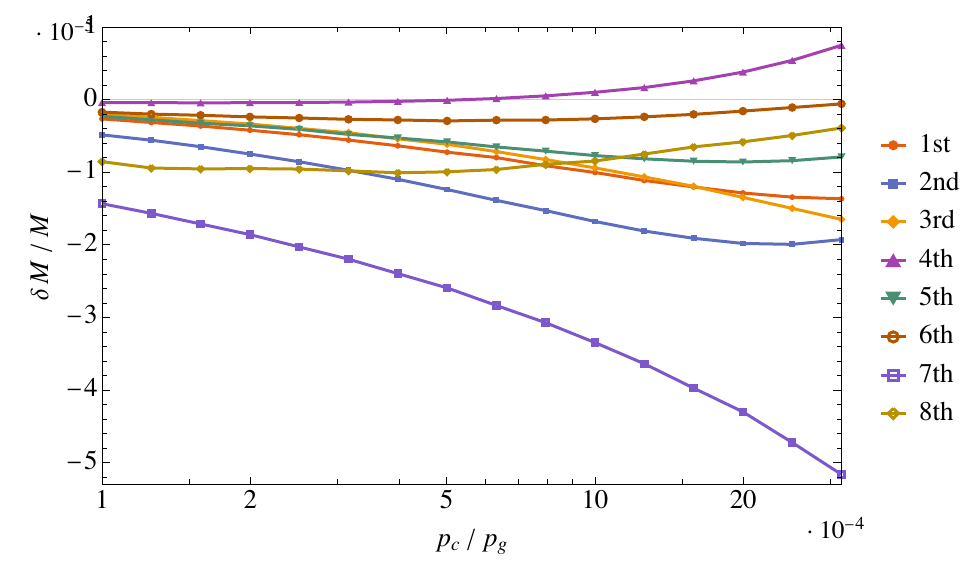}%
    \subcaption{with EOS-2}
    \label{fig:EFTcorr_eos2}%
  \end{minipage}%
  \caption{ 
    Fractional mass corrections $\delta M_i/M$ from the eight EFT operators as functions of the central pressure $p_c$, for (a) EOS-1 \eqref{eq:eos1_num} and (b) EOS-2 \eqref{eq:eos2_num}. The curves labeled ``1st''--``8th'' correspond to $i=1,\ldots,8$, and $M$ denotes the gravitational mass of the corresponding background solution. The EFT couplings $\zeta_i$ are factored out, so the physical fractional mass correction contributed by each operator is $\zeta_i\delta M_i/M$.
}
  \label{fig:m_cor_eft}
\end{figure}%

\noindent
\textbf{Mass corrections. }
\figref{fig:m_cor_eft} compares the fractional mass corrections $\delta M_i/M$ generated by the individual EFT operators. For the normalization adopted here, the corrections remain of order $10^{-5}$-$10^{-4}$,
\footnote{Note again that the actual mass correction is $\zeta_i \delta M_i$, and that all perturbed quantities exhibited here are normalized by $\zeta_i$. This means that the net sign and value of these quantities would change based on the EFT parameters.} 
but their signs and dependence on the central pressure differ substantially among the operators.

For EOS-1, most of the operators produce a negative mass correction whose magnitude increases with $p_c$, except $\delta M_4$, which takes small positive values for denser solutions. The seventh operator gives the largest response throughout the sequence and exhibits a particularly rapid growth in magnitude. 

The operator dependence is more nonmonotonic for EOS-2. The seventh operator again gives the dominant negative correction and grows monotonically in magnitude with $p_c$. By contrast, the first, second, and fifth corrections initially become more negative but reach minima at intermediate central pressures and partially recover toward the high-pressure end. We note that these turnovers tend to happen when the background stellar mass takes the maximal value. Most notably, the fourth correction changes sign and grows rapidly on the positive side at large $p_c$, reaching a magnitude of order
$10^{-5}$. 

These results indicate that increasing the central pressure or using a harder EOS does not simply enhance all EFT corrections. Each operator probes a different combination of the background curvature and matter profile, and the relative importance of the operators changes along the stellar sequence. Comparing the two EOSs, EOS-1 generally gives larger absolute mass
corrections over their common range of central pressures.
This tendency is particularly clear for the second, seventh, and
eighth operators. The fourth operator is a notable exception, since its positive high-pressure response is substantially larger for EOS-2. The different signs and pressure dependences also imply that cancellations among operators can vary from one stellar configuration to another.

Recalling the similar analysis under the scalar-tensor theory families \cite{Numajiri:2023uif, Cui:2024nkr}, these tendencies can be explained by the effective energy density stemming from the modification in gravity theory. Thus, we check these profiles for notable EFT corrections (first, fourth, and seventh) next.

\begin{figure}[p]%
  \begin{minipage}[t]{0.5\linewidth}%
    \centering%
    \includegraphics[keepaspectratio, width=\linewidth]{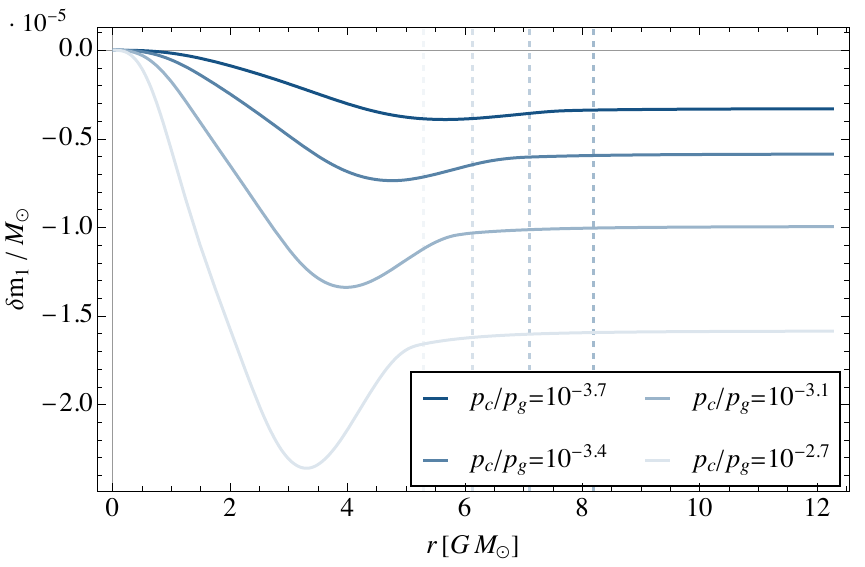}%
    \subcaption{$\delta m_1 (r)$}%
    \label{fig:dm1}%
  \end{minipage}%
  \begin{minipage}[t]{0.5\linewidth}%
    \centering%
    \includegraphics[keepaspectratio, width=\linewidth]{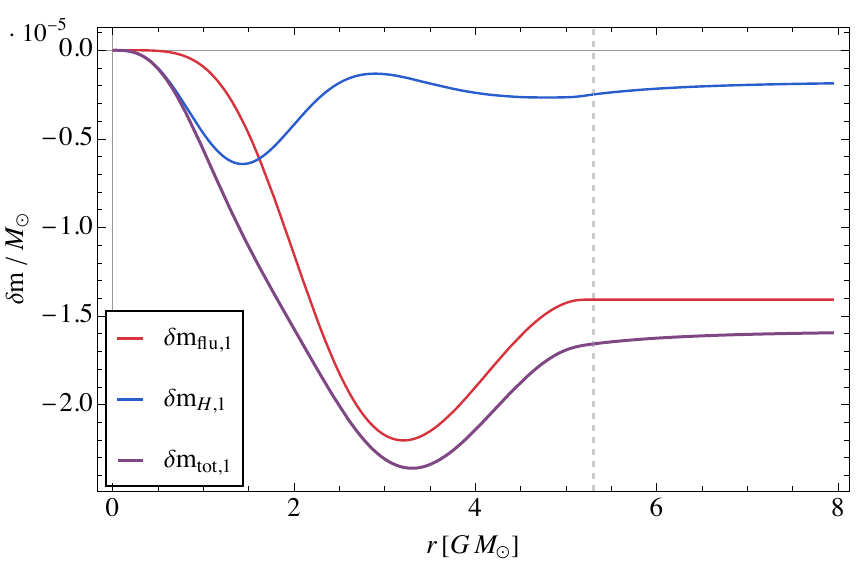}%
    \subcaption{$\delta m_{\mathrm{flu}, 1}, \delta m_{H,1}, \delta m_{1}$}
    \label{fig:dm1_comp}%
  \end{minipage}%
  \\[5pt]
  \begin{minipage}[t]{0.5\linewidth}%
    \centering%
    \includegraphics[keepaspectratio, width=\linewidth]{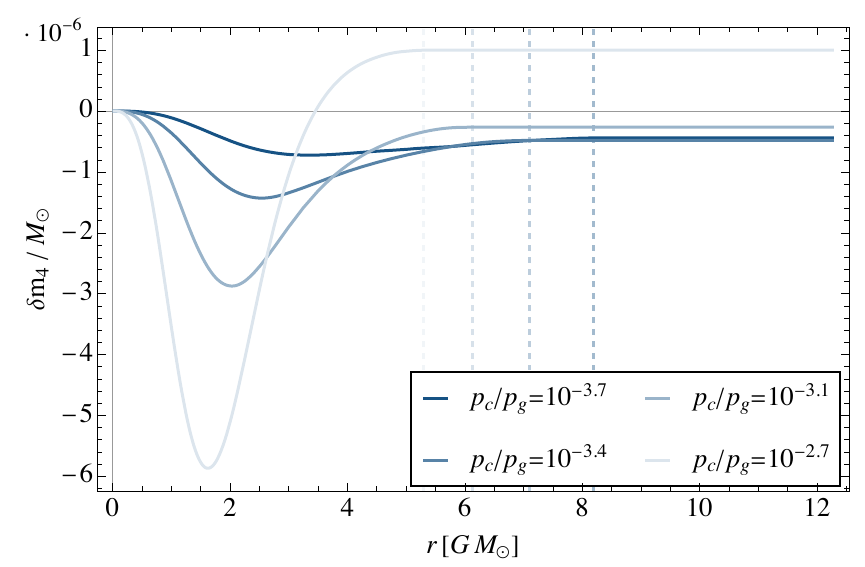}%
    \subcaption{$\delta m_4 (r)$}%
    \label{fig:dm4}%
  \end{minipage}%
  \begin{minipage}[t]{0.5\linewidth}%
    \centering%
    \includegraphics[keepaspectratio, width=\linewidth]{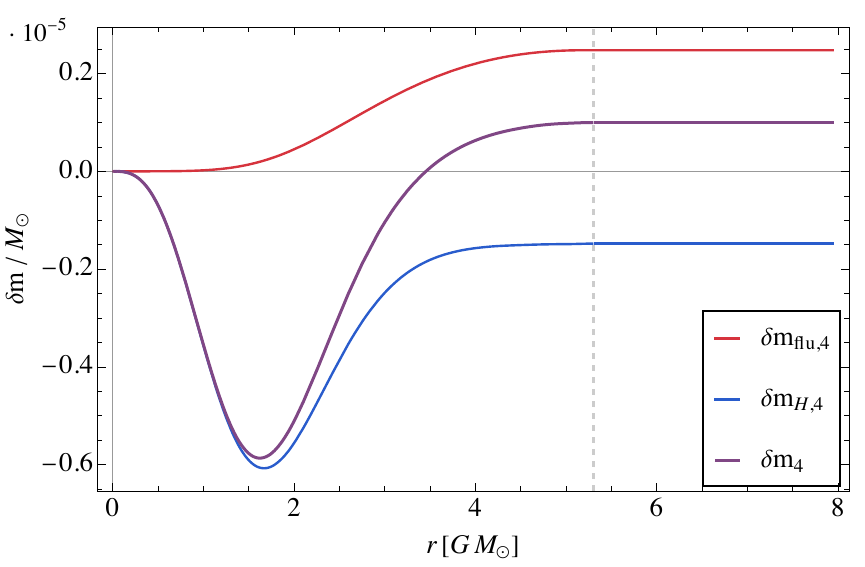}%
    \subcaption{$\delta m_{\mathrm{flu}, 4}, \delta m_{H,4}, \delta m_{4}$}
    \label{fig:dm4_COMP}%
  \end{minipage}%
  \\[5pt]
  \begin{minipage}[t]{0.5\linewidth}%
    \centering%
    \includegraphics[keepaspectratio, width=\linewidth]{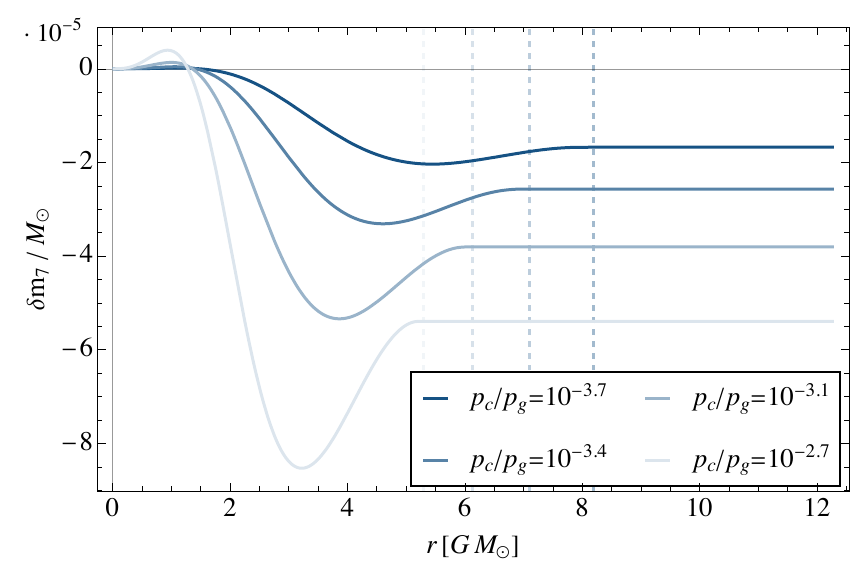}%
    \subcaption{$\delta m_7 (r)$}%
    \label{fig:dm7}%
  \end{minipage}%
  \begin{minipage}[t]{0.5\linewidth}%
    \centering%
    \includegraphics[keepaspectratio, width=\linewidth]{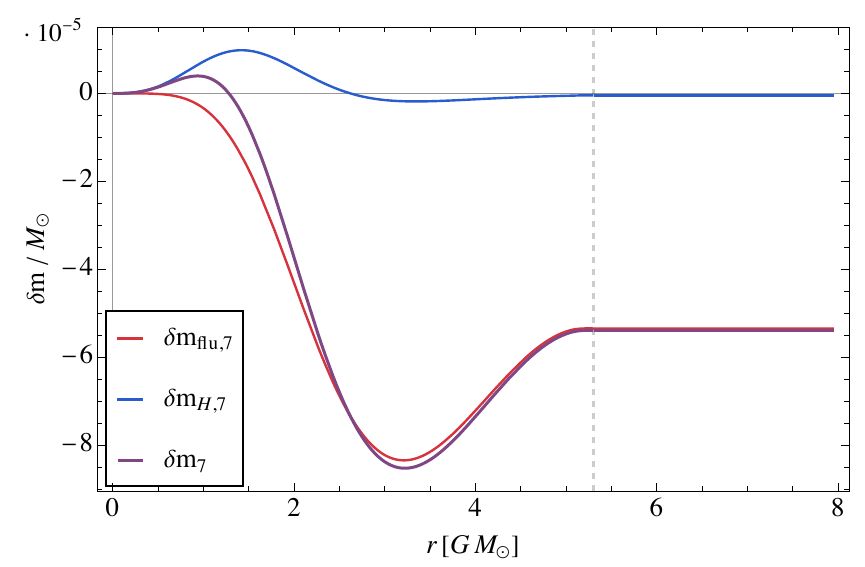}%
    \subcaption{$\delta m_{\mathrm{flu}, 7}, \delta m_{H,7}, \delta m_{7}$}
    \label{fig:dm7_COMP}%
  \end{minipage}%
  \caption{(Left column): Profiles of the perturbed mass function $\delta m_i$ with EOS-1. (Right column): Each component in $\delta m_i$. Red, blue, and purple curves show contributions from the fluid perturbation $\delta m_{\mathrm{flu},i}$, EFT-interaction $\delta m_{H,i}$, and total $\delta m_i$, respectively. Grey dotted vertical lines denote the surfaces. The central pressure is $p_c = 10^{-2.7}p_g$.}
  \label{fig:eft_prof_EOS1}
\end{figure}%
\begin{figure}[p]%
  \begin{minipage}[t]{0.5\linewidth}%
    \centering%
    \includegraphics[keepaspectratio, width=\linewidth]{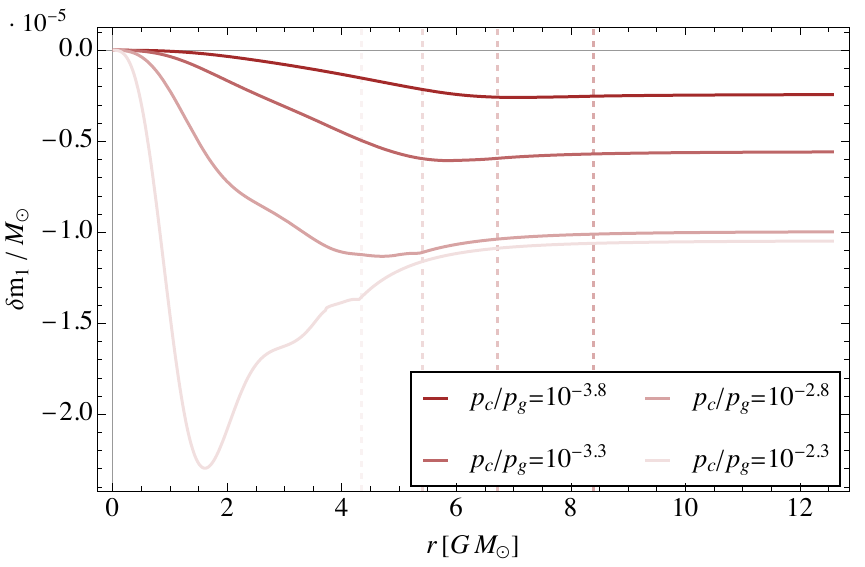}%
    \subcaption{$\delta m_1 (r)$}%
    \label{fig:dm1_pw}%
  \end{minipage}%
  \begin{minipage}[t]{0.5\linewidth}%
    \centering%
    \includegraphics[keepaspectratio, width=\linewidth]{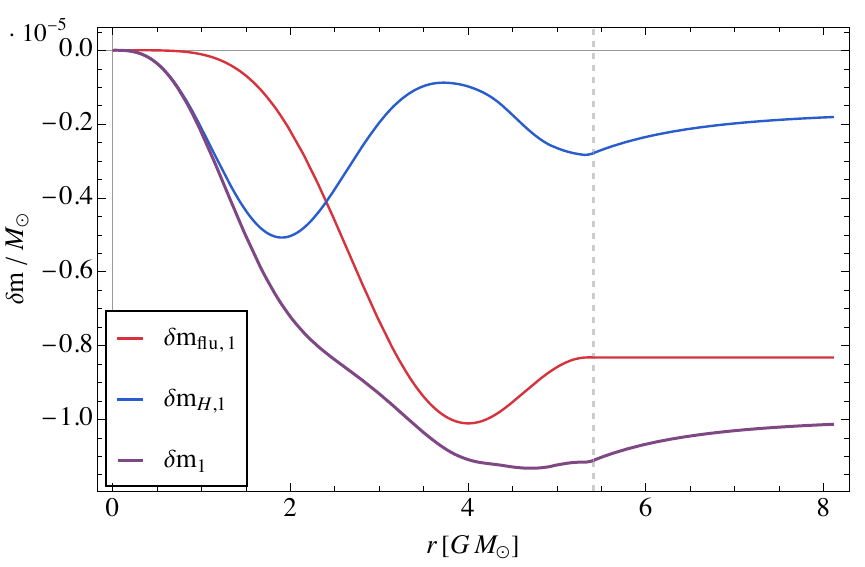}%
    \subcaption{$\delta m_{\mathrm{flu}, 1}, \delta m_{H,1}, \delta m_{1}$}
    \label{fig:dm1_comp_pw}%
  \end{minipage}%
  \\
  \begin{minipage}[t]{0.5\linewidth}%
    \centering%
    \includegraphics[keepaspectratio, width=\linewidth]{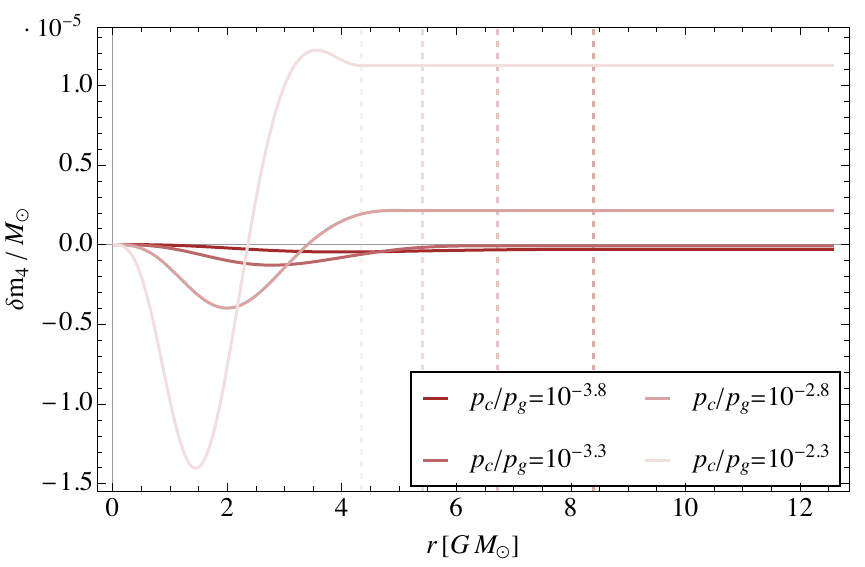}%
    \subcaption{$\delta m_4 (r)$}%
    \label{fig:dm4_pw}%
  \end{minipage}%
  \begin{minipage}[t]{0.5\linewidth}%
    \centering%
    \includegraphics[keepaspectratio, width=\linewidth]{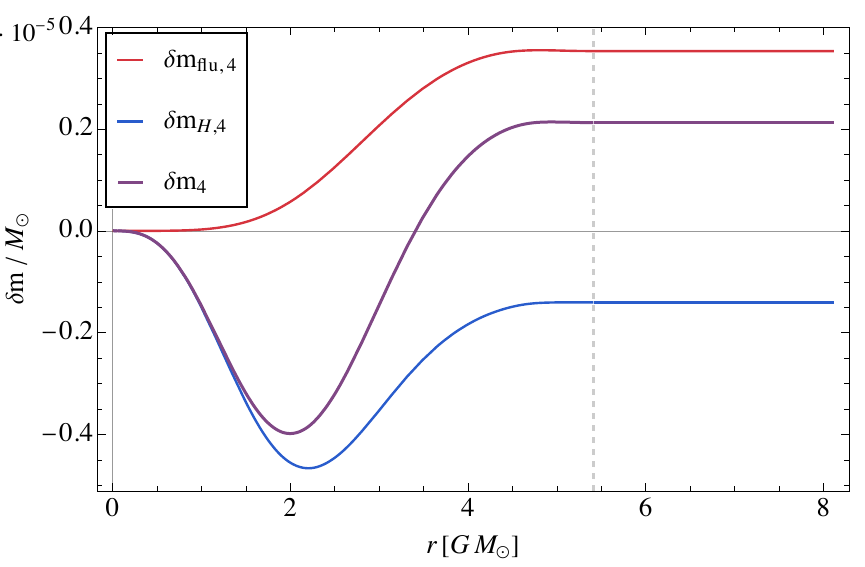}%
    \subcaption{$\delta m_{\mathrm{flu}, 4}, \delta m_{H,4}, \delta m_{4}$}
    \label{fig:dm4_COMP_pw}%
  \end{minipage}%
  \\
  \begin{minipage}[t]{0.5\linewidth}%
    \centering%
    \includegraphics[keepaspectratio, width=\linewidth]{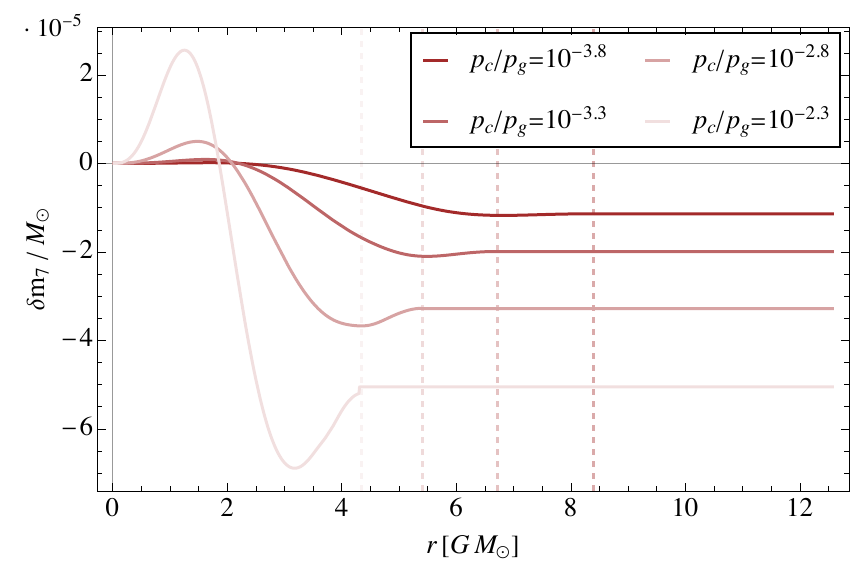}%
    \subcaption{$\delta m_7 (r)$}%
    \label{fig:dm7_pw}%
  \end{minipage}%
  \begin{minipage}[t]{0.5\linewidth}%
    \centering%
    \includegraphics[keepaspectratio, width=\linewidth]{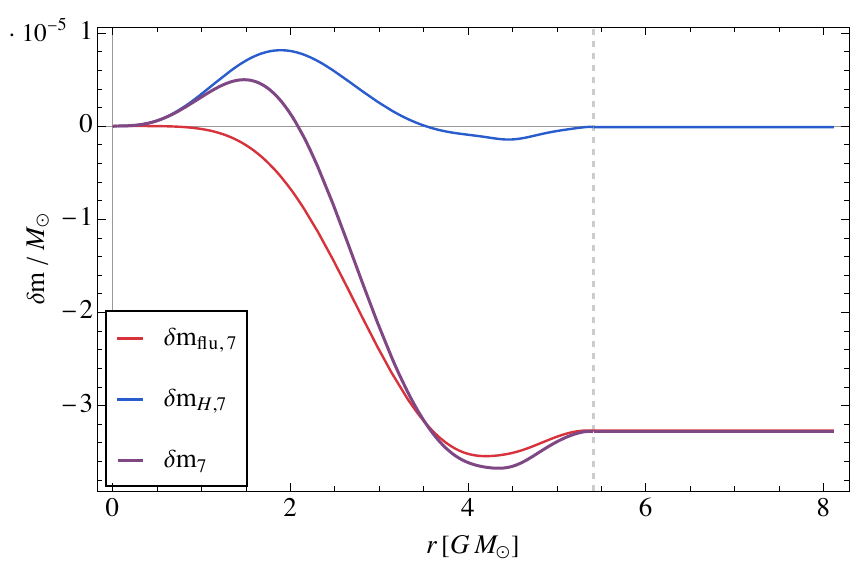}%
    \subcaption{$\delta m_{\mathrm{flu}, 7}, \delta m_{H,7}, \delta m_{7}$}
    \label{fig:dm7_COMP_pw}%
  \end{minipage}%
  \caption{(Left column): Profiles of the perturbed mass function $\delta m_i$ with EOS-2. (Right column): Breakdown of $\delta m_i$ with $p_c = 10^{-2.8}p_g$.}
  \label{fig:eft_prof_EOS2}
\end{figure}%

\textbf{Mass and effective energy profiles. }
\figref{fig:eft_prof_EOS1} shows the mass-function corrections $\delta m_i (r)$ for $i=1,4,$ and $7$ with EOS-1. The left panels display $\delta m_i(r)$ at several central pressures, with lighter curves corresponding to higher pressures. The right panels show the fluid contribution $\delta m_{\mathrm{flu},i}$, the direct EFT contribution $\delta m_{H,i}$, and their sum $\delta m_i$ in red, blue, and purple, respectively, for $p_c=10^{-2.7}p_g$. The vertical dotted lines indicate the stellar surfaces.

All three EFT corrections $\delta m_i$ develop a negative minimum in the stellar interior and subsequently increase toward the surface. The decreasing and increasing portions of these profiles correspond to negative and positive corrections to the effective energy density, respectively. For the lower-central-pressure configurations shown, this compensation is insufficient for all three operators, yielding negative asymptotic mass corrections. The first and seventh corrections remain negative asymptotically throughout the displayed sequence, whereas the fourth becomes positive at the highest central pressure. These results agree with the trends in \figref{fig:m_cor_eft}.

The decomposition reveals how the fluid response and the direct EFT source differently combine to produce these profiles. For the first operator $i=1$, \figref{fig:dm1_comp} shows that the pronounced negative minimum and the subsequent recovery are mainly associated with the fluid contribution $\delta m_{\mathrm{flu}, 1}$. The direct EFT contribution $\delta m_{H,1}$ has a nonmonotonic radial profile but remains negative over the displayed range, and both contributions are negative asymptotically. Outside the star, the fluid contribution becomes constant because the fluid perturbation vanishes, whereas $\delta m_{H,1}$ continues to vary. This reflects the nonvanishing source of the cubic Riemann operator on the Ricci-flat Schwarzschild background. Consequently, $\delta m_1$ approaches $\delta M_1$ only asymptotically as the exterior source decays. By contrast, the direct sources of the fourth and seventh operators vanish in the vacuum exterior, where both components of their mass corrections become constant.

For the fourth operator $i=4$, the negative interior minimum is dominated by the direct EFT contribution, as seen in \figref{fig:dm4_COMP}. Farther out, $\delta m_{H,4}$ rises substantially but remains negative at the surface. Meanwhile, the fluid contribution $\delta m_{\mathrm{flu}, 4}$ becomes positive and grows toward the surface. For the configuration shown here, this positive fluid contribution exceeds the remaining negative direct EFT contribution, yielding $\delta M_4 = \delta m_4 (r_s) >0$. The small asymptotic correction therefore results from cancellations both between different radial regions and between the fluid and direct EFT contributions, despite the appreciable negative mass-function correction in the interior. This balance also suggests that changes in the stellar profile can affect the magnitude and sign of the fourth mass correction.

For the seventh operator $i=7$, \figref{fig:dm7_COMP} shows that the fluid response $\delta m_{\mathrm{flu}, 7}$ dominates both the deep negative minimum and the recovery in the outer region. The direct EFT contribution $\delta m_{H,7}$ initially produces a positive bump, subsequently becomes negative, and approaches a value much smaller in magnitude than the fluid contribution near the surface. Its positive and negative source contributions thus largely cancel upon radial integration. The sizable negative
asymptotic correction $\delta M_7$ is consequently determined mainly by the induced fluid response, even though the direct EFT
contribution has a nontrivial profile inside the star.

\figref{fig:eft_prof_EOS2} shows the corresponding results for EOS-2, with the decomposition in the right panels evaluated at $p_c=10^{-2.8}p_g$. The same qualitative pattern is retained: the first and seventh operators yield negative asymptotic mass corrections, while the fourth becomes positive for sufficiently large central pressure. The fluid response again dominates the net negative correction for the seventh operator, whereas the positive fluid contribution overcomes the negative net direct EFT contribution for the fourth. Comparing the stellar sequences over their common range of central pressures, together with \figref{fig:m_cor_eft}, the negative mass corrections are generally reduced in magnitude for EOS-2, while the positive fourth correction is enhanced. Thus, the change of EOS shifts the balance toward more positive net mass corrections without changing the qualitative roles of the two contributions. This does not imply that every interior contribution is uniformly suppressed; the asymptotic mass shift depends on their cumulative balance.

These differences among the operators reflect their distinct curvature contractions and derivative structures. The first, fourth, and seventh operators involve the Riemann tensor, the Ricci tensor, and derivatives of the Ricci tensor, respectively. After order reduction, they probe different combinations of the background geometry and matter profile, with the seventh operator involving higher derivatives. Their effects on the total mass therefore depend on both the direct EFT source and the fluid response it induces.

\textbf{Constraint on EFT parameters. }
We now discuss the implications of our results for constraints on the EFT parameters $\zeta_i$. The present analysis alone does not provide robust observational bounds. First, our numerical solutions depend on the assumed EOS. Variations in the EOS can modify the stellar mass--radius and mass--central-pressure relations in ways that mimic the effects of modification in gravity side. Stellar mass information alone is therefore generally insufficient to disentangle EOS uncertainties from those of gravity theory \cite{Numajiri:2023uif}.

A further degeneracy arises when several EFT operators contribute simultaneously. The corrections shown above are normalized by the dimensionless couplings $\zeta_i = \beta_i/(r_N^4\Lambda^4)$. The total correction to physical quantities is given as the sum of each EFT correction with this $\zeta_i$. For example, the total stellar mass is given by
\begin{align*}
    M_{\mathrm{tot}}
    = M + \sum_{i=1}^{8}\zeta_i\delta M_i
    + \order{\zeta^2},
\end{align*}
where $M$ is the background mass. Indeed, since we impose no a priori restrictions on the signs of the couplings, contributions from different operators may partially cancel. Series data of a single observable can therefore hardly constrain each parameter independently.

Nonetheless, let us derive an illustrative constraint on the parameters by assuming that only one of the eight operators remains. As a minimal condition,
\footnote{Strictly speaking, perturbative consistency requires that the metric corrections remain sufficiently small compared with their background values throughout the spacetime. This local requirement may impose more stringent constraints on the EFT parameters.}
we require that the first-order mass correction remain smaller than the background mass:
\begin{align}
    \frac{|\zeta_i\delta M_i|}{M}<1.
\end{align}
The largest normalized mass responses in \figref{fig:m_cor_eft} reach $|\delta M_i/M| < 10^{-4}$ over the stellar sequences considered. Adopting this largest response as a common reference gives the indicative condition
\begin{align}
    |\zeta_i| < 10^4, \quad
    \Longleftrightarrow \quad
    \frac{|\beta_i|^{1/4}}{\Lambda}
    < r_g
    \sim \order{1}\,\mathrm{km},
    \label{eq:bound_zeta}
\end{align}
with the normalization $r_N=r_g/10$ used in this paper.

This reference length is smaller than the characteristic upper limits reported in gravitational waveform analyses \cite{Liu:2024atc, Maenaut:2024oci} of existing data and quasi-periodic oscillation analyses \cite{Allahyari:2025bvf}, although the choice of independent operators differs among previous works.
This result can be explained by the relevant curvature scale of each situation. In BH spacetime, the relevant curvature scale is that around the horizon. For example, the curvature scale $\ell_C$ around the horizon of a Schwarzschild BH can be characterized by (the inverse of) the Kretschmann scalar, which is evaluated as
\begin{align*}
    \ell_C = \qty(R_{\mu\nu\rho\sigma}R^{\mu\nu\rho\sigma})^{-\frac{1}{4}}
    = \qty(\frac{\sqrt{3}}{2G^2M^2} )^{-\frac{1}{2}}
    \sim 16 \cdot \qty(\frac{M}{10\; M_\odot})\; \mathrm{km},
\end{align*}
This is the same order as the bounds in \cite{Liu:2024atc, Maenaut:2024oci, Allahyari:2025bvf}. On the other hand, the relevant curvature scale $\ell_C$ for NSs is that at the stellar center, due to the regularity and high compactness of this system.
\footnote{In addition, the bound \eqref{eq:bound_zeta} is obtained by the hierarchy of the stellar mass itself, rather than physics on the stellar surface, which is typically placed at $r \sim 7\text{--}10 \; G M_\odot \sim 10 \; \mathrm{km}$.}
In the hydrostatic system we have used, this scale becomes
\begin{align*}
    \ell_C = \qty[64\pi^2 \qty(\frac{5}{3}\epsilon_c^2+2\epsilon_c p_c + 3 p_c^2)]^{-\frac{1}{4}},
\end{align*}
which is roughly $\ell_C \sim 2.0 \; \mathrm{km}$ for the solution with $p_c = 10^{-2.7} p_g$ under EOS-1 \eqref{eq:eos1_num}. This value is the order of the bound \eqref{eq:bound_zeta} we obtained. Hence, tests with NSs may explore the gravitational theory at the scale of the stellar center, which can be more stringent than those around the horizon of $\sim 10\; M_\odot$ size BHs.
However, we again stress that this bound is illustrative, and further analysis is necessary to estimate an observationally accessible bound, for the reasons stated above.

\section{Discussion and Conclusion}
\label{sec:conclusion}

In this work, we have investigated perturbative corrections to static, spherically symmetric compact stars in the EFT of gravity with all dimension-six operators involving cubic curvature contractions and derivatives of curvature, among which eight parity-even operators contribute to the equations of motion. We formulated the corrections to the metric and perfect-fluid variables at first order in the EFT couplings around GR-based relativistic stellar backgrounds. 
Unlike in a Ricci-flat vacuum geometry like BHs, all eight operators can contribute inside matter, allowing stellar structure to probe interactions whose direct contributions vanish in the vacuum exterior.

A central requirement of this analysis is sufficient smoothness of the EOS. After the reduction of the field equations using the background equations, the higher derivatives entering the EFT-oriented source terms are rephrased as those in the EOS. They can then render conventional polytropic and piecewise-polytropic descriptions \cite{Read2008iy} singular at the low-pressure regime (i.e., near the stellar surface) and at transitions between different branches. We therefore introduced a regularized polytropic EOS \eqref{eq:EOSreg} and a smoothly interpolated piecewise model \eqref{eq:eos_reg_pw}, which are softened in these regions. Within the range examined, the low-pressure regularization changes the background mass and metric only weakly, whereas the stellar radius defined by a fixed pressure threshold is substantially more sensitive. We emphasize again that these parametrizations are just modifications to the approximation criteria for actual nuclear-matter EOSs, not a suggestion of new physics. 

Our numerical results (\figref{fig:m_cor_eft}) demonstrate that, for the operator conventions adopted here, the responses in the stellar mass normalized by the couplings $\zeta_i$ are predominantly negative. In particular, the seventh operator $\mathcal{L}^{(7)}_{\rm D6} = \nabla_\sigma R_{\mu \nu} \nabla^\sigma R^{\mu \nu} $ produces the largest negative mass correction for both EOS models (Single-piece regularized model \eqref{eq:eos1_num} and smoothed-piecewise model \eqref{eq:eos2_num}). The contribution from the fourth operator $\mathcal{L}^{(4)}_{\rm D6} =R\indices{_\mu^\nu} R\indices{_\nu^\rho} R \indices{_\rho^\mu}$ behaves differently, yielding a positive response at sufficiently high central pressure. Although EOS-1 generally gives larger absolute mass responses over the common range of central pressures, this tendency is not universal, and several responses for EOS-2 vary nonmonotonically along the stellar sequence. Thus, increasing the central pressure does not uniformly enhance the corrections.

The radial mass profiles $\delta m_i$ (FIGs.~\ref{fig:eft_prof_EOS1},~\ref{fig:eft_prof_EOS2}) clarify how these global responses arise. For the representative operators examined here ($\mathcal{L}^{(1)}_{\rm D6}=R\indices{_\mu_\nu^\rho^\sigma} R\indices{_\rho_\sigma^\delta^\gamma} R\indices{_\delta_\gamma^\mu^\nu}, \; \mathcal{L}^{(4)}_{\rm D6} =R\indices{_\mu^\nu} R\indices{_\nu^\rho} R \indices{_\rho^\mu}, \; \mathcal{L}^{(7)}_{\rm D6} = \nabla_\sigma R_{\mu \nu} \nabla^\sigma R^{\mu \nu}$), we have shown that the decomposition into the direct EFT contribution $\delta m_{H,i}$ and the induced fluid response $\delta m_{\mathrm{flu},i}$ reveals distinct patterns of cancellation.
For the fourth operator's contribution, as an example, the positive fluid response $\delta m_{\mathrm{flu}, 4}$ outweighs the negative integrated EFT contribution $\delta m_{H,4}$ at sufficiently high central pressure, yielding
$\delta M_4>0$. In contrast, for the seventh operator, positive and negative contributions from different radial
regions largely cancel in $\delta m_{H,7}$, leaving a sizable negative mass correction $\delta M_7 <0$ dominated by the induced fluid response $\delta m_{\mathrm{flu},7}$. Such a difference in the details of the mass and the effective energy corrections may have distinct implications for stellar phenomena that are sensitive to the internal structure of compact stars. They may therefore provide a key to distinguishing the effects of different EFT operators. We leave this for future investigation.

Extending the present analysis to (slowly) rotating compact stars would allow us to study corrections from the parity-odd operators, which vanish in spherical symmetry. Although previous studies of rotating black holes already provide a vacuum test of some operators \cite{Cano:2019ore, Cano:2022wwo}, rotating stars would let us assess how all of the operators work, including $\delta_3\widetilde R_{\mu\nu\rho\sigma}R^{\mu\rho}R^{\nu\sigma}$, which is absent in vacuum. We leave this direction as future work.

Another interesting direction is to investigate EFT-corrected ``universal relations''. As stated in the last part of the previous section, stellar mass alone leaves EOS uncertainty as well as uncertainty from gravity theory \cite{Numajiri:2021nsc}. Including further quantities, such as the moment of inertia, tidal deformability, spin-induced multipoles, and quasi-normal mode frequencies, it is known that they obey quasi-universal relations \cite{Andersson:1996pn, Andersson:1997rn, Yagi:2013bca, Yagi:2013awa, Yagi:2013sva, Maselli:2013mva, Yagi:2014bxa, Chakrabarti:2013tca, Kumar:2019xgp, Chatziioannou:2018vzf, Sotani:2021kiw, Zhao:2022tcw}, that are nearly independent of the underlying EOSs. They have not only been used in the actual analysis of the gravitational wave data in GW170817 \cite{LIGOScientific:2018cki, LIGOScientific:2018dkp}, but have also drawn attention, as we can purely test gravity theory through these relations. In particular, some modified gravity theories have been shown to have meaningful deviations from GR-based relations \cite{Doneva:2015hsa, Doneva:2016xmf, Blazquez-Salcedo:2022pwc, Lam:2024azd}. We expect that such an analysis can also be applicable to the EFT of gravity, providing a possible theory-agnostic way to probe extended gravity. 
For the EFT operators studied here, each EFT correction at the core and outer layers can show distinct radial profiles. Since it is implied that the crust contribution dominates in the universal relation, it would be interesting to check the relation between how these relations are corrected and the typical feature of each EFT correction confirmed in this paper.


\section*{Acknowledgement}

We thank Ryo Kanazawa for his contributions to the early stages of this research. We also acknowledge the use of ChatGPT for editorial assistance in preparing this manuscript. The work of KN is supported by the Japan Society for the Promotion of Science (JSPS) Grant-in-Aid for Scientific Research No.~26K17143. The work of PH is supported by the Postdoctoral Fellowship Program of the China Postdoctoral Science Foundation under Grant No.~GZC20252203 and by the National Natural Science Foundation of China (NSFC) under Grant No.~12547116. The work of YP is supported by the National Natural Science Foundation of China (NSFC) under Grants Nos.~12575076 and 12247103 and by the National Key R\&D Program under Grant No.~2022YFE0134300. The work of SM is supported in part by JSPS KAKENHI under Grants Nos.~JP24K07017 and JP26K25627 and by the World Premier International Research Center Initiative (WPI), MEXT, Japan.

\clearpage
\appendix

\section{Concrete form of EFT corrections \label{sec:appEFT}}

In this section, we list all covariant effective energy-momentum tensors stemming from the eight EFT interactions. The parity-even part of the dimension-six operators consists of
\begin{align}
    \mathcal{L}_{\rm D6}
    = &
    \sum^{8}_{i=1} \beta_i \mathcal{L}^{(i)}_{\rm D6}.
\end{align}
where
\begin{align}
    &\mathcal{L}^{(1)}_{\rm D6}
    =R\indices{_\mu_\nu^\rho^\sigma}
    R\indices{_\rho_\sigma^\delta^\gamma}
    R\indices{_\delta_\gamma^\mu^\nu},
    \quad
    \mathcal{L}^{(2)}_{\rm D6}
    =R_{\mu \nu \rho \sigma} R^{\mu \nu \rho \sigma} R, 
    \quad
    \mathcal{L}^{(3)}_{\rm D6}
    =R_{\mu \nu \rho \sigma} R^{\mu \rho} R^{\nu \sigma}
    \nn
    &
    \mathcal{L}^{(4)}_{\rm D6} 
    =R\indices{_\mu^\nu} R\indices{_\nu^\rho} 
    R \indices{_\rho^\mu},
    \quad
    \mathcal{L}^{(5)}_{\rm D6}
    =R_{\mu \nu} R^{\mu \nu} R,
    \quad
    \mathcal{L}^{(6)}_{\rm D6} = R^3, \nn
    &\mathcal{L}^{(7)}_{\rm D6}=
    \nabla_\sigma R_{\mu \nu} \nabla^\sigma R^{\mu \nu},
    \quad
    \mathcal{L}^{(8)}_{\rm D6} 
    =\nabla_\mu R \nabla^\mu R.
\end{align}
Then we can define the effective energy-momentum tensor made from these operators
\begin{align}
    H^{(i)}_{\mu\nu} \equiv
    \frac{1}{\sqrt{-g}} \frac{\delta \qty( \sqrt{-g}\mathcal{L}^{(i)}_{\rm D6})}{\delta g^{\mu\nu}}.
\end{align}
The concrete expressions are below:
\begin{align}
    H^{(1)}_{\mu\nu}
    =& 3 R\indices{_\mu^\alpha^\beta^\gamma} R\indices{_\nu_\alpha^\rho^\sigma} R\indices{_\beta_\gamma_\rho_\sigma} 
    -\frac{1}{2} g_{\mu\nu} R\indices{_\alpha_\beta^\rho^\sigma}
    R\indices{^\alpha^\beta^\gamma^\delta} R\indices{_\gamma_\delta_\rho_\sigma}
    + 6 R\indices{_\nu^\alpha^\beta^\gamma} \nabla_{(\alpha} \nabla_{\rho)} 
    R\indices{_\mu^\rho_\beta_\gamma}
    \nn
    &
    + 6 R\indices{_\mu^\alpha^\beta^\gamma} \nabla_{(\alpha} \nabla_{\rho)} 
    R\indices{_\nu^\rho_\beta_\gamma}
    + 6 \nabla_\alpha R\indices{_\mu^\alpha^\beta^\gamma} \nabla_\rho
    R\indices{_\nu^\rho_\beta_\gamma}
    + 6 \nabla_\alpha R\indices{_\nu^\rho_\beta_\gamma} \nabla_\rho
    R\indices{_\mu^\alpha^\beta^\gamma} ,
    \nonumber \\[5pt]
    H^{(2)}_{\mu\nu}
    =& 2 R R\indices{_\mu^\alpha^\beta^\gamma} R\indices{_\nu_\alpha_\beta_\gamma}
    + G_{\mu\nu} R\indices{_\alpha_\beta_\rho_\sigma} R\indices{^\alpha^\beta^\rho^\sigma}
    - 2 R\indices{^\alpha^\beta^\rho^\sigma} \nabla_{(\mu} \nabla_{\nu)} 
    R\indices{_\alpha_\beta_\rho_\sigma}
    -2 \nabla_\mu R\indices{^\alpha^\beta^\rho^\sigma} \nabla_\nu R\indices{_\alpha_\beta_\rho_\sigma}
    \nn
    &
    + 4 R \nabla_{(\alpha}\nabla_{\beta)} R\indices{_\mu^\alpha_\nu^\beta}
    + 8 \nabla^{(\alpha} R \nabla^{\beta)} R\indices{_\mu_\alpha_\nu_\beta}
    + 4 R\indices{_\mu_\alpha_\nu_\beta} \nabla^{(\alpha} \nabla^{\beta)} R
    + 2 g_{\mu\nu} R\indices{^\alpha^\beta^\rho^\sigma} \Box R\indices{_\alpha_\beta_\rho_\sigma} 
    \nn
    &
    + 2 g_{\mu\nu} \nabla_\gamma R\indices{^\alpha^\beta^\rho^\sigma} \nabla^\gamma R\indices{_\alpha_\beta_\rho_\sigma} ,
    \nonumber \\[5pt]
    H^{(3)}_{\mu\nu}
    =&3R\indices{_{(\mu}^\alpha} R\indices{^\beta^\gamma}R\indices{_{\nu)}_\beta_\alpha_\gamma}
    -\frac{1}{2} g\indices{_\mu_\nu}R\indices{^\alpha^\beta}R\indices{^\gamma^\delta} R\indices{_\alpha_\gamma_\beta_\delta}
    -R\indices{_{(\mu}^\alpha}\nabla_{|\alpha}
    \nabla_{\beta|} R\indices{_{\nu)}^\beta}
    -\nabla_{\alpha}
    R\indices{_\mu^\alpha}\nabla_{\beta}
    R\indices{_\nu^\beta}
    \nn 
    &
    +2\nabla^{\alpha} R\indices{_\mu_\nu}\nabla_{\beta}
    R\indices{_\alpha^\beta}
    +R\indices{^\alpha^\beta}\nabla_{\beta}
    \nabla_{\alpha}R\indices{_\mu_\nu}
    -R\indices{_{(\mu}^\alpha}\nabla_{|\beta}
    \nabla_{\alpha|}R\indices{_{\nu)}^\beta}
    \nn 
    &
    +R\indices{_\mu_\nu}\nabla_{\beta}\nabla_{\alpha}
    R\indices{^\alpha^\beta}
    -\nabla_{\alpha}R\indices{_\nu_\beta}\nabla^{\beta}
    R\indices{_\mu^\alpha}
    +2\nabla_{(\mu}
    R\indices{^\alpha^\beta}\nabla_{|\gamma|}
    R\indices{_{\nu)}_\alpha_\beta^\gamma}
    \nn 
    &
    +2R\indices{^\alpha^\beta}\nabla_{\gamma}
    \nabla_{(\mu}R\indices{_{\nu)}_\alpha_\beta^\gamma}
    +R\indices{_\mu_\alpha_\nu_\beta}\Box R\indices{^\alpha^\beta}
    +R\indices{^\alpha^\beta}\Box 
    R\indices{_\mu_\alpha_\nu_\beta}
    \nn 
    &
    +2\nabla_{(\mu}
    R\indices{_{\nu)}_\alpha_\beta_\gamma}\nabla^{\gamma}
    R\indices{^\alpha^\beta}
    +2\nabla_{\gamma}
    R\indices{_\mu_\alpha_\nu_\beta}\nabla^{\gamma}
    R\indices{^\alpha^\beta}
    +2R\indices{_{(\mu}_{|\alpha}_\beta_{\gamma|}}
    \nabla^{\gamma}
    \nabla_{\nu)}R\indices{^\alpha^\beta}
    \nn 
    &
    +2g\indices{_\mu_\nu}\nabla^{\gamma}
    R\indices{^\alpha^\beta}\nabla_{\delta}
    R\indices{_\alpha_\gamma_\beta^\delta}
    +g\indices{_\mu_\nu}R\indices{^\alpha^\beta}
    \nabla_{\delta}\nabla_{\gamma}
    R\indices{_\alpha^\gamma_\beta^\delta}
    +g\indices{_\mu_\nu}
    R\indices{_\alpha_\gamma_\beta_\delta}
    \nabla^{\delta}\nabla^{\gamma}
    R\indices{^\alpha^\beta}
    \nonumber \\[5pt]
    H^{(4)}_{\mu\nu}
    =&
    3  R\indices{_\mu^\alpha}   R\indices{_\nu^\beta}   R\indices{_\alpha_\beta} 
    - \frac{1}{2}  g\indices{_\mu_\nu}   R\indices{_\alpha^\gamma}   R\indices{^\alpha^\beta}  R\indices{_\beta_\gamma} 
    - 3 \nabla_{(\mu} R\indices{_{\nu)}^\alpha} \nabla_{\beta} R\indices{_\alpha^\beta} 
    - 3  R\indices{^\alpha^\beta}  \nabla_{\beta} \nabla_{(\mu} R\indices{_{\nu)}_\alpha}
    \nn
    &
    - 3  R\indices{_{(\mu}^\alpha}  \nabla_{|\beta|} \nabla_{\nu)} R\indices{_\alpha^\beta}  
    + 3  R\indices{_{(\mu}^\alpha}  \Box R\indices{_{\nu)}_\alpha} 
    + \frac{3}{2}  g\indices{_\mu_\nu}   R\indices{^\alpha^\beta}  \nabla_{\beta} \nabla_{\gamma} R\indices{_\alpha^\gamma} 
    \nn
    &
    + 3 \nabla_{\beta} R\indices{_\nu_\alpha} \nabla^{\beta} R\indices{_\mu^\alpha} 
    - 3 \nabla_{(\mu} R\indices{_{|\alpha}_{\beta|}} \nabla^{\beta} R\indices{_{\nu)}^\alpha} 
    + \frac{3}{2}  g\indices{_\mu_\nu}  \nabla_{\alpha} R\indices{^\alpha^\beta} \nabla_{\gamma} R\indices{_\beta^\gamma} 
    + \frac{3}{2}  g\indices{_\mu_\nu}   R\indices{^\alpha^\beta}  \nabla_{\gamma} \nabla_{\beta} R\indices{_\alpha^\gamma} 
    \nn
    &
    + \frac{3}{2}  g\indices{_\mu_\nu}  \nabla_{\beta} 
    R\indices{_\alpha_\gamma} \nabla^{\gamma} 
    R\indices{^\alpha^\beta}
    \nonumber 
    \nn
    H^{(5)}_{\mu\nu}
    =& R\indices{_\mu_\nu}   R\indices{_\alpha_\beta}   R\indices{^\alpha^\beta} 
    + 2  R\indices{_\mu^\alpha}   R\indices{_\nu_\alpha}  R 
    - \frac{1}{2}  g\indices{_\mu_\nu}   R\indices{_\alpha_\beta}   R\indices{^\alpha^\beta} R 
    - 2 R\indices{^\alpha^\beta}  \nabla_{(\mu}\nabla_{\nu)}R\indices{_\alpha_\beta} 
    - 2 \nabla_{\mu}
    R\indices{^\alpha^\beta} \nabla_{\nu}
    R\indices{_\alpha_\beta}
    \nn
    &
    - 2\nabla_{(\mu}R \nabla_{|\alpha|}R\indices{_{\nu)}^\alpha} 
    - 2R \nabla_{\alpha}\nabla_{(\mu}
    R\indices{_{\nu)}^\alpha} 
    + R \Box R\indices{_\mu_\nu} 
    + R\indices{_\mu_\nu}  \Box R 
    -2 \nabla_{(\mu}
    R\indices{_{\nu)}_\alpha} \nabla^{\alpha}
    R 
    \nn
    &
    + 2 \nabla_{\alpha}
    R\indices{_\mu_\nu} \nabla^{\alpha}R 
    - 2 R\indices{_{(\mu}_{|\alpha|}}  \nabla^{\alpha}
    \nabla_{\nu)} R 
    + 2  g\indices{_\mu_\nu}  \nabla^{\alpha}
    R \nabla_{\beta}
    R\indices{_\alpha^\beta} 
    \nn
    &
    + g\indices{_\mu_\nu}  R \nabla_{\beta}\nabla_{\alpha}R\indices{^\alpha^\beta} 
    + g\indices{_\mu_\nu}   R\indices{_\alpha_\beta}  \nabla^{\beta}\nabla^{\alpha}R 
    + 2  g\indices{_\mu_\nu}   R\indices{^\alpha^\beta}  \Box R\indices{_\alpha_\beta} 
    + 2  g\indices{_\mu_\nu}  \nabla_{\gamma}
    R\indices{_\alpha_\beta} \nabla^{\gamma}
    R\indices{^\alpha^\beta}
    \nonumber \\[5pt]
    H^{(6)}_{\mu\nu}
    =& 3 R_{\mu\nu} R^2 
    -\frac{1}{2} g_{\mu\nu} R^3
    -6 R \nabla_{(\mu} \nabla_{\nu)} R
    -6 \nabla_\mu R \nabla_\nu R
    +6 g_{\mu\nu} R \Box R
    +6 g_{\mu\nu} \nabla_\alpha R \nabla^\alpha R,
    \nonumber \\[5pt]
    H^{(7)}_{\mu\nu}
    =& \nabla_{\mu} R^{\alpha\beta} \nabla_{\nu} R_{\alpha\beta}
    +2 \nabla_{\alpha} \nabla_{(\mu} \Box R\indices{_{\nu)}^\alpha}
    + 2\nabla_{(\mu} R\indices{_{\nu)}^\alpha} \nabla_{\beta} R\indices{_\alpha^\beta}
    +2 R^{\alpha\beta} \nabla_{\beta} \nabla_{(\mu} R_{\nu)\alpha}
    \nn
    &
    -2 R\indices{_{(\mu}^\alpha} \nabla_{|\beta|} \nabla_{\nu)} R\indices{_\alpha^\beta}
    -g_{\mu\nu} \nabla_{\alpha} \nabla_{\beta} \Box R^{\alpha\beta}
    - 2 R\indices{_{(\mu}^\alpha} \Box R_{\nu)\alpha}
    - \Box \Box R_{\mu\nu}
    - 2\nabla_{(\mu} R_{|\alpha\beta|} \nabla^{\beta} R\indices{_{\nu)}^\alpha}
    \nn
    &
    - \frac{1}{2} g_{\mu\nu} \nabla_{\gamma} R_{\alpha\beta} \nabla^{\gamma} R^{\alpha\beta}
    \nonumber \\[5pt]
    H^{(8)}_{\mu\nu}
    =& 2 \nabla_{(\mu} \nabla_{\nu)} \Box R + \nabla_\mu R \nabla_\nu R
    - 2 R_{\mu\nu} \Box R 
    - \frac{1}{2} g_{\mu\nu} \nabla_\alpha R \nabla^\alpha R
    - 2 g_{\mu\nu} \Box^2 R.
\end{align}

\section{Note on the coordinate transformation}
\label{sec:appGAUGE}

Here we summarize the possible coordinate options and the gauge transformation. The spherically symmetric and static perturbation on the metric can be generally expressed as follows:
\begin{align}
    \dd{s}^2 
    = - (f_0 (r) + \delta f (r)) \dd{t}^2
    + (g_0 (r) + \delta g (r)) \dd{r}^2
    +  r^2 (1 + \delta C (r)) \dd{\Omega}^2.
\end{align}
The possible perturbative gauge transformation that preserves the above form of the metric is generated by
\begin{align}
    \xi^{\mu} = \qty{\xi^0(t), \xi^1(r), 0, 0},
    \label{eq:gauge_trsf_vec}
\end{align}
which induces
\begin{align}
    &\delta f \rightarrow \delta f + f_0' \xi^1 + 2 f_0 \dot{\xi}^0, 
    \nn
    & \delta g \rightarrow \delta g + g_0' \xi^1 + 2 g_0 \xi^{1\prime}, 
    \nn
    & \delta C \rightarrow \delta C + \frac{2}{r} \xi^1, 
\end{align}
Note that the functional form of the generating vector \eqref{eq:gauge_trsf_vec} is fixed in order to eliminate flux off-diagonal components within the metric. In addition, $\xi^0$ should be a linear function of time to preserve time-independence.
To implement the usual notion of the ``radius'', it is convenient to retain the areal radius unchanged by including perturbations. The corresponding gauge choice is
\begin{align}
    \xi^1 = - \frac{r}{2} \delta C.
\end{align}
The remaining gauge freedom is $\xi^0$, which gives a constant perturbative reparametrization of time. We fix this gauge degree by requiring $f_0 + \delta f \to 1$, or equivalently $\delta f \to 0$, at $r \to \infty$.

 
\bibliography{Refs}
\bibliographystyle{JHEP}

\end{document}